\documentclass[10pt,3p,times]{elsarticle}
\usepackage{graphicx} 
\usepackage{amsmath}
\usepackage{amssymb}
\usepackage{booktabs}
\usepackage{microtype}
\usepackage{makecell}
\usepackage{hyperref}
\usepackage{multirow}
\usepackage{tikz}
\usetikzlibrary{positioning,arrows.meta,calc}
\usepackage{subcaption}

\journal{Latex Template}

\title{Scalable parameter estimation of open quantum systems using encoder-decoder architectures}

\author[1]{Sandra Stankovic\corref{cor1}}
\author[1]{Shahram Dehdashti}
\author[1]{Alonso Viladomat}
\author[1]{Janis Nötzel}
\author[2,3]{Jeanette Lorenz}
\author[1]{Pramod Bhatotia}

\cortext[cor1]{Corresponding author}

\affiliation[1]{
    institution={Technical University of Munich},
    city={Munich},
    country={Germany}}

\affiliation[2]{
    institution={Ludwig-Maximilian University},
    city={Munich},
    country={Germany}}

\affiliation[3]{
    institution={Fraunhofer Institute for Cognitive Systems},
    city={Garching},
    country={Germany}
}

\begin{document}

\begin{frontmatter}
    \begin{abstract}
    Characterizing open quantum systems is a key challenge for scaling quantum processors, as conventional tomography becomes prohibitively costly with system size and repeated measurements. We develop a lightweight, amortized deep-learning framework that infers Hamiltonian and dissipation parameters directly from sparse, time-resolved expectation-value trajectories. A compact conditional encoder-decoder is combined with tailored external driving protocols to enhance parameter identifiability and resolve degeneracies that hinder inference. Once trained, the model enables rapid parameter estimation without computationally intensive optimization for each new trajectory. For two-qubit systems, a short coherent drive covering only $12.5\%$ of the observation window raises the state-averaged coefficient of determination of the core Hamiltonian and dissipation parameters to $R^2>0.96$ with mean absolute errors of about $3$--$4\%$ of the sampled parameter ranges. The framework retains $R^2>0.87$ for the exchange coupling and both dissipation rates in chains of up to seven qubits. A nearest-neighbor refinement in the learned latent space reduces the root-mean-square parameter error by up to $16\%$. With only $13\mathrm{k}$--$23\mathrm{k}$ network parameters and millisecond inference times, our approach offers an efficient alternative to conventional characterization. These results demonstrate the potential of sparse dynamical data and deep learning for fast, scalable system identification and real-time characterization of multi-qubit open quantum processors.
    \end{abstract}

\end{frontmatter}

\section{Introduction}
\label{sec:sec1}

The realization of scalable and fault-tolerant quantum computing remains challenging due to the sensitivity of quantum systems to their environments \cite{Campbell2017, Bonhomme2026, Paler2015}. Unlike classical information carriers, quantum states are intrinsically fragile, and uncontrolled environmental interactions can induce decoherence, relaxation, dephasing, and deviations from ideal dynamics \cite{Nandhini2022Review, Schlosshauer2019Decoherence}. These effects arise from unavoidable couplings between computational qubits and their thermal, electromagnetic, material, and control environments, necessitating the treatment of realistic quantum processors as open quantum systems \cite{Rost2025LongTimeErrorMitigating}. As quantum architectures increase in size and complexity, accurately characterizing these interactions is essential for reliable control, high-fidelity operation, and scalable fault-tolerant computation.

Accurate knowledge of system dynamics is also fundamental to quantum error correction, optimal control, and gate implementation \cite{Tripathi2025Benchmarking, Eisert2020}. In practice, however, the parameters governing a quantum processor are neither perfectly known nor necessarily stationary. Hamiltonian parameters may vary with device conditions, while dissipative processes depend on microscopic system-environment interactions. Characterization therefore cannot be reduced to one-time calibration; practical quantum devices require efficient methods for identifying the coherent and dissipative mechanisms underlying their observed dynamics \cite{Guimareas2023NoiseAssisted, Yuchen2025CalibrationProtocol, Werninghaus2021Calibration}. The central challenge is to infer physically meaningful parameters from measurements that provide only partial information about the quantum state.

Characterizing noisy quantum operations is consequently an inverse problem: given measurement data generated by an unknown quantum process, one seeks to infer the underlying physical parameters \cite{Gebhart2023}. Quantum process tomography (QPT) \cite{Torlai2023Quantum, Merkel2013} and gate set tomography (GST) \cite{BlumeKohout2017GST, Nielsen2021gatesettomography} provide systematic frameworks for this task, but generally require extensive state preparation, control, and measurement resources that become increasingly demanding with Hilbert-space dimension \cite{Youssry2020}. Moreover, full process reconstruction is not necessarily the most direct or efficient route to estimating the smaller set of physically meaningful parameters governing a specific device \cite{Zhang2014, Zhou2012Markovian}. These limitations motivate direct inference of dynamical parameters from experimentally accessible, time-dependent observables.

The challenge is particularly pronounced when measurements are restricted to expectation values of a limited set of observables. Such measurements provide only partial information about the evolving state, and distinct combinations of Hamiltonian and dissipative parameters may generate similar observable trajectories \cite{Zhang2014}. The resulting inverse problem can therefore be ill-conditioned or non-unique \cite{Burgarth2014, Xue2021}. This parameter-identifiability problem becomes increasingly important in multi-qubit systems, where inter-qubit interactions and environmental processes can produce correlated effects in measured signals. Effective characterization must thus address both the nonlinear mapping from dynamics to parameters and the fundamental question of which parameters are identifiable from the available observations.

Deep learning provides a promising framework for such nonlinear inverse problems. Neural networks can learn mappings between dynamical observations and latent physical quantities without requiring an explicit optimization procedure for each measurement instance \cite{Li2020NETT}. Recent studies have demonstrated the utility of machine learning for quantum state reconstruction \cite{Morgillo2024QuantumStateReconstruction}, quantum control \cite{Niu2019UniversalQuantumControl}, and dynamical-system modeling \cite{Dalgaard2022DynamicalCost, Rajendra2020DynamicalSystems}. However, a purely black-box approach may reproduce observed trajectories without uniquely or physically resolving the underlying system parameters. Incorporating dynamical consistency into the learned representation is therefore essential for reliable open-system identification.

In this work, we introduce a deep-learning framework for inverse characterization of multi-qubit open quantum systems from experimentally accessible, time-resolved expectation-value trajectories. A compact conditional encoder--decoder learns the inverse mapping from observed dynamics to Hamiltonian and environmental parameters, avoiding a separate optimization for every measurement record, while a generative branch reconstructs the observed trajectories from the inferred parameters and thereby constrains the learned representation. We evaluate the framework on one-dimensional nearest-neighbor chains of up to seven qubits, across several driving protocols and noise models, and ask whether sparse dynamical observations contain sufficient information to identify the hidden parameters. We show that appropriately designed driving protocols substantially improve identifiability, and that a refinement in the learned latent space suppresses outlier predictions in poorly conditioned regimes.

The main contributions of this work are:

\begin{itemize}
\item \textbf{Systematic identifiability analysis and drive design:} We establish the connection between Lindblad dynamics, trajectory-based parameter inference, and identifiability, characterize degeneracies arising from partial observations, and demonstrate how appropriately selected driving configurations can break these degeneracies.

\item \textbf{Lightweight and scalable inverse-characterization architecture:} We develop a compact conditional encoder-decoder that maps experimentally accessible expectation-value trajectories directly to Hamiltonian and dissipation parameters. The framework achieves high-precision parameter recovery with a small parameter footprint and scales to coupled systems of up to seven qubits across diverse driving protocols and environmental models.

\item \textbf{Joint parameter inference and dynamical reconstruction:} We introduce a generative branch that reconstructs the measured trajectories from the inferred parameters and the initial-state label, providing an additional dynamical constraint and enabling simultaneous characterization of hidden parameters and their observable consequences.

\item \textbf{Latent-space refinement for robust inference:} We develop a refinement procedure on the learned latent manifold to identify and correct anomalous predictions, improving parameter-estimation reliability without substantially increasing network complexity.
\end{itemize}

The remainder of the paper is organized as follows. Section \ref{sec:sec2} reviews related work on quantum parameter estimation and machine-learning approaches to open quantum systems. Section \ref{sec:sec3} introduces the theoretical framework, including the Lindblad dynamics and Hamiltonian model. Section \ref{sec:sec4} formulates the inverse problem, analyzes parameter identifiability, and presents the proposed architecture, training objective, and latent-space refinement. Section \ref{sec:sec5} describes the dataset generation and implementation details, while Section \ref{sec:sec6} evaluates the framework across system sizes, environmental noise models, and driving protocols, including latent-space refinement and inference robustness. Finally, Section \ref{sec:sec7} concludes the paper and discusses extensions toward larger-scale and experimentally deployed multi-qubit quantum processors.

\section{Related Work}
\label{sec:sec2}

\subsection{Quantum System Identification}

Quantum system identification seeks to infer unknown dynamical parameters from measurements of a quantum system. Experimental studies have demonstrated that Hamiltonian parameters can be recovered from dynamical measurements using Bayesian inference \cite{Wang2017Experimental} and classical estimation methods \cite{Dutt2023Active, Luchnikov2022, Hou2017}. Related approaches have also been developed for learning the dynamics of open quantum systems \cite{Bairey2020Learning}, demonstrating that temporal measurement records can contain sufficient information to identify underlying system properties.

More recently, neural networks have emerged as powerful tools for quantum state identification and characterization. In particular, neural-network-based approaches have been used for quantum state identification \cite{Youssry2024Experimental, Nurdin2025, Wang2024SimulationAssisted} and quantum state tomography \cite{Torlai2018Neural, Hangleiter2024Robustly}, including in the presence of measurement noise \cite{Morgillo2024QuantumStateReconstruction, Torlai2019, Lohani2022}. Neural networks have also been applied to related characterization tasks, such as noise-channel identification \cite{Jintao2022} and quantum noise spectroscopy \cite{Scarpetta2025}. These results highlight the ability of learned representations to extract physically relevant information from measurement data and reduce the cost of conventional characterization methods. However, while neural approaches have been extensively explored for identifying or reconstructing quantum states and processes, their application to the direct estimation of the physical parameters governing the underlying system dynamics remains comparatively less explored.

\subsection{Physics-Informed Networks for Physical Inference}

Physics-informed neural networks (PINNs) incorporate governing equations or physical constraints directly into the training objective, enabling neural networks to address both forward and inverse problems \cite{Raissi2019PINN, Luo2025PINNReview, Hvatov2023}. They have been successfully applied to a broad range of physical systems, including fluid dynamics \cite{Lee2025PINNRepetitiveInitialization, Parfenyev2024Inferring}, continuum mechanics \cite{Henkes2022ContMechPINN, Difonzo2025physics}, and differential-equation-constrained inverse problems \cite{Farea2025QCPINN, Xiao2024}.

Applications to quantum systems have recently emerged, including optimal quantum control \cite{Norambuena2024, Batra2026}, noise detection \cite{DeLima2026Inverse}, and Hamiltonian and parameter learning \cite{Biswas2026Learning, Liu2025, Castelano2024Freezing}. However, quantum applications of physics-informed learning remain comparatively limited, and many existing approaches focus primarily on solving or optimizing a single inverse problem. For quantum characterization, an important additional consideration is the computational cost of repeated parameter inference as experimental conditions or device parameters change.

\subsection{Encoder--Decoder Architectures for Dynamical-System Inference}

Encoder--decoder architectures provide a data-driven framework for inferring physical parameters from time-dependent measurements \cite{Silva2025, Aitken2021}. An encoder maps an entire measurement trajectory into a compact latent representation, from which the observed trajectory can be reconstructed and the underlying parameters predicted. Processing the complete time series allows the network to combine information from different stages of the evolution rather than relying on individual measurements or short temporal windows \cite{Mousavi2025, Sondak2020ReducedBasis}. Once trained, such a network estimates parameters from unseen trajectories in a single forward pass, without a separate optimization for each measurement record \cite{Zeng2024Autoencoders}. Unlike physics-informed approaches, it learns the trajectory-to-parameter mapping from representative data, which makes it attractive for repeated characterization.

Latent representations also make it possible to exploit similarities between trajectories from nearby parameter regimes. Autoencoder-based reduced-order methods represent complex dynamics in lower-dimensional spaces while retaining essential features \cite{Sondak2020ReducedBasis}, and combining autoencoders with local interpolation exploits relationships between neighboring parameter regimes in the latent space \cite{He2023gLaSDI}. Such approaches are particularly useful in sparsely sampled regions of parameter space.

\subsection{Research Gap}

Existing approaches demonstrate the effectiveness of both physics-informed learning and neural sequence models for dynamical-system inference, but their use for quantum parameter estimation remains relatively unexplored. In particular, limited attention has been given to sequence-to-parameter models that infer Hamiltonian and environmental parameters directly from sparse expectation-value trajectories, to how the choice of drive and initial state determines whether those parameters are identifiable at all, and to how such models behave as the number of qubits grows.

This work addresses this gap with a conditional encoder--decoder architecture trained on Lindblad simulations and augmented by latent-space neighborhood interpolation. Rather than embedding the master equation in the loss, as in physics-informed neural networks, the model enforces dynamical consistency through a decoder that must regenerate the measured trajectory from the inferred parameters. The resulting model combines fast, amortized parameter inference with local corrections that exploit the geometry of the learned representation. This provides a practical alternative to repeatedly solving optimization problems for each measurement record, while improving robustness when measurement trajectories fall in sparsely sampled regions of the training distribution.

\section{Theoretical Background}
\label{sec:sec3}

\subsection{Open-System Dynamics}

A realistic quantum processor constitutes an open quantum system whose coupling to an external environment gives rise to dynamics that cannot, in general, be described by a pure-state representation. The state of the system is therefore represented by a density operator $\rho(t) \in \mathcal{B}(\mathcal{H})$, satisfying
\begin{equation}
\begin{gathered}
\rho(t) = \rho^\dagger(t), \qquad
\rho(t) \geq 0, \qquad
\mathrm{Tr}[\rho(t)] = 1,
\end{gathered}
\end{equation}
which express Hermiticity, positive semi-definiteness, and unit trace, respectively \cite{Sabbaghzadeh2007, Marinescu2012, Djordjevic2021}.

Under the Markovian approximation, which is typically justified in the weak system--environment coupling regime when environmental correlation times are much shorter than the characteristic timescales of the system dynamics, the evolution of the density operator can be described by the Gorini--Kossakowski--Sudarshan--Lindblad (GKSL) master equation \cite{Manzano2020Lindblad,Breuer2016Colloquium,Banerjee2018OpenQuantumSystems}:
\begin{equation}
\frac{d\rho(t)}{dt}
=
\mathcal{L}_t[\rho(t)]
=
-i[H(t),\rho(t)]
+
\sum_k \mathcal{D}[C_k]\,\rho(t),
\label{eq:gksl}
\end{equation}
where $\hbar=1$, $H(t)$ is the system Hamiltonian, and $\mathcal{L}_t$ denotes the (possibly time-dependent) generator of the quantum dynamical evolution. The dissipative contribution associated with the jump operator $C_k$ is defined by the Lindblad dissipator
\begin{equation}
\mathcal{D}[C_k]\,\rho
=
C_k \rho C_k^\dagger
-
\frac{1}{2}
\left\{
C_k^\dagger C_k,\rho
\right\},
\label{eq:lindblad_dissipator}
\end{equation}
where $\{A,B\}=AB+BA$ denotes the anticommutator. The first term on the right-hand side of Eq.~\eqref{eq:gksl} describes coherent evolution generated by the Hamiltonian $H(t)$, whereas the dissipative terms account for irreversible processes induced by the environment, including population relaxation and decoherence. For a time-independent generator, this equation generates a dynamical semigroup. In the time-dependent case, it describes a time-local quantum evolution.

\subsection{Quantum System Model and Dynamics}
\label{sec:system_model}

We consider a one-dimensional chain of $N$ interacting qubits with Hilbert space $\mathcal{H} = \left(\mathbb{C}^{2}\right)^{\otimes N}$. The system dynamics are governed by an intrinsic Hamiltonian, an externally applied coherent drive, parameter fluctuations, and local environmental dissipative channels.

The time-independent intrinsic Hamiltonian $H_0$ is taken to have the anisotropic Heisenberg (XXZ) form with site-dependent local fields:
\begin{equation}
\begin{aligned}
H_0
&=
\frac{1}{2}
\sum_{i=1}^{N}
\Delta_i\,\sigma_z^{(i)}
+
J
\sum_{i=1}^{N-1}
\left(
\sigma_x^{(i)}\sigma_x^{(i+1)}
+
\sigma_y^{(i)}\sigma_y^{(i+1)}
\right)
+
\chi
\sum_{i=1}^{N-1}
\sigma_z^{(i)}\sigma_z^{(i+1)},
\end{aligned}
\label{eq:intrinsic_hamiltonian}
\end{equation}
where $\sigma_\alpha^{(i)}$, with $\alpha \in \{x,y,z\}$, denotes the Pauli operator $\sigma_\alpha$ acting on qubit $i$ and as the identity on all other qubits. The local detunings $\Delta_i$ represent site-dependent qubit-frequency offsets arising from fabrication inhomogeneity and control-field drifts. The coupling constant $J$ quantifies the nearest-neighbor transverse ($XX+YY$) exchange interaction strength, governing coherent excitation transport along the chain. The coefficient $\chi$ characterizes the longitudinal ($ZZ$) cross-Kerr-type interaction strength, inducing state-dependent energy shifts and conditional phase accumulation. All Hamiltonian parameters are real-valued, ensuring $H_0$ is Hermitian.

The chain is subjected to a global coherent drive described by
\begin{equation}
H_{\mathrm{drive}}(t)
=
\Omega(t)
\sum_{i=1}^{N}
\sigma_x^{(i)},
\label{eq:drive_hamiltonian}
\end{equation}
where $\Omega(t)$ is the time-dependent drive envelope. The drive acts simultaneously on all qubits, inducing transitions between computational-basis states. Together with the local detunings and inter-qubit interactions ($J, \chi$), the applied drive determines the coherent system response.

The nominal system Hamiltonian is expressed as
\begin{equation}
H_{\mathrm{sys}}(t)=H_0+H_{\mathrm{drive}}(t).
\label{eq:total_hamiltonian}
\end{equation}

We consider two configurations for the Hamiltonian frequency shift model: a static longitudinal shift and a temporally varying random telegraph shift.

\paragraph{Case I: Static parameter shift}

In the static model, the contribution produces a constant longitudinal frequency shift,
\begin{equation}
H_{\mathrm{shift}}^{\mathrm{static}}
=
\frac{\delta_{\mathrm{shift}}}{2}
\sum_{i=1}^{N}
\sigma_z^{(i)},
\label{eq:static_environment}
\end{equation}
where $\delta_{\mathrm{shift}}$ sets the magnitude of a global frequency offset that shifts all qubit resonance frequencies uniformly. The prefactor $1/2$ makes this term equal to the time average of the telegraph shift of Case~II below, since $\xi(t)$ occupies each of its two values half of the time. The static model is used in all experiments except those in the DMN environment. The total Hamiltonian takes the form
\begin{equation}
H_{\mathrm{static}}(t)
=
H_{\mathrm{sys}}(t)
+
H_{\mathrm{shift}}^{\mathrm{static}}
=
H_0
+
H_{\mathrm{drive}}(t)
+
H_{\mathrm{shift}}^{\mathrm{static}}.
\label{eq:static_total_hamiltonian}
\end{equation}

\paragraph{Case II: Random telegraph shift}

In the time-varying model, the frequency shift evolves according to a random telegraph process. The corresponding shift Hamiltonian is given by
\begin{equation}
H_{\mathrm{shift}}^{\mathrm{RTN}}(t)
=
\delta_{\mathrm{shift}}\,\xi(t)
\sum_{i=1}^{N}
\sigma_z^{(i)},
\label{eq:rtn_hamiltonian}
\end{equation}
where $\delta_{\mathrm{shift}}$ is the amplitude of the frequency variation and $\xi(t)\in\{0,1\}$ is a stochastic process that switches between its two states with transition rate $\Gamma_{\mathrm{flip}}$ \cite{Bena2006,Likens2023Telegraph}. The transition rate $\Gamma_{\mathrm{flip}}$ sets the characteristic timescale and temporal correlation structure of the shift dynamics. 

For an individual realization $\xi_m(t)$ of the stochastic process, the total Hamiltonian is
\begin{equation}
\begin{aligned}
H_{\xi_m}(t)
&= H_{\mathrm{sys}}(t)
+ \delta_{\mathrm{shift}}\,\xi_m(t)
\sum_{i=1}^{N}\sigma_z^{(i)} \\
&= H_0
+ H_{\mathrm{drive}}(t)
+ \delta_{\mathrm{shift}}\,\xi_m(t)
\sum_{i=1}^{N}\sigma_z^{(i)}.
\end{aligned}
\label{eq:rtn_total_hamiltonian}
\end{equation}
Each realization thus generates a distinct time-dependent Hamiltonian and a corresponding conditional system state. Because $\xi(t)$ is a two-state Markov jump process, the qubit frequencies switch between two values; we therefore refer to this setting as the \emph{dichromatic Markovian noise} (DMN) environment.

\paragraph{Markovian relaxation and dephasing}

In addition to the Hamiltonian dynamics, the system is subject to Markovian population relaxation and pure dephasing \cite{Krantz2019Guide}. These environmental noise channels destroy quantum superposition states and dissipate energy, and are described by local Lindblad jump operators,
\begin{equation}
C_r^{(i)}
=
\sqrt{\gamma}\,\sigma_-^{(i)},
\qquad
C_d^{(i)}
=
\sqrt{2\gamma_m}\,\sigma_z^{(i)},
\label{eq:jump_operators}
\end{equation}
where
\begin{equation}
\sigma_-^{(i)}
=
|0\rangle\langle 1|_i
=
\frac{1}{2}
\left(
\sigma_x^{(i)}+i\sigma_y^{(i)}
\right)
\end{equation}
is the lowering operator acting on qubit $i$, which maps the excited state $|1\rangle$ to the ground state $|0\rangle$. Here and throughout, $\sigma_z|0\rangle=|0\rangle$ and $\sigma_z|1\rangle=-|1\rangle$. The parameter $\gamma$ denotes the population-relaxation rate ($\Gamma_1 = 1/T_1$), which characterizes energy dissipation from the excited state to the ground state. The parameter $\gamma_m$ parametrizes pure dephasing, i.e.\ phase randomization without energy exchange.

With the normalization adopted in Eq.~\eqref{eq:jump_operators}, the dephasing contribution for qubit $i$ is
\begin{equation}
\mathcal{D}[C_d^{(i)}]\rho
=
2\gamma_m
\left(
\sigma_z^{(i)}\rho\sigma_z^{(i)}-\rho
\right).
\label{eq:dephsasing}
\end{equation}

Consequently, for an isolated qubit, the off-diagonal density-matrix elements decay at a total transverse rate
\begin{equation*}
    \Gamma_2 = \frac{1}{T_2} = \frac{\gamma}{2} + \gamma_m,
\end{equation*}
i.e.\ the pure-dephasing time is $T_\phi=1/(\gamma_m)$.

Combining the Hamiltonian evolution with these dissipative processes, the density operator obeys the general master equation
\begin{equation}
\begin{aligned}
\frac{d\rho(t)}{dt}
={}&
-i[H(t),\rho(t)]
+
\sum_{i=1}^{N}
\mathcal{D}[C_r^{(i)}]\rho(t)
+
\sum_{i=1}^{N}
\mathcal{D}[C_d^{(i)}]\rho(t),
\end{aligned}
\label{eq:general_master}
\end{equation}
where the Hamiltonian $H(t)$ in Eq.~\eqref{eq:general_master} is specified by the selected fluctuation model ($H_{\mathrm{static}}(t)$ or $H_{\xi_m}(t)$).

For the static fluctuation model, $H(t)=H_{\mathrm{static}}(t)$ and $\rho(t)$ is the density operator describing the system evolution. For the RTN model, each noise realization $\xi_m(t)$ defines a conditional density operator $\rho_{\xi_m}(t)$, which obeys the master equation with $H(t)=H_{\xi_m}(t)$. The state averaged over $N_{\mathrm{run}}$ independent noise realizations is then
\begin{equation}
\overline{\rho}(t)
=
\frac{1}{N_{\mathrm{run}}}
\sum_{m=1}^{N_{\mathrm{run}}}
\rho_{\xi_m}(t).
\label{eq:ensemble_average}
\end{equation}
This ensemble average captures the statistical effect of the temporally correlated parameter fluctuations.

\section{Methodology}
\label{sec:sec4}

The proposed framework aims to jointly infer the underlying physical parameters from observable dynamical time traces and learn a generative forward model of the system dynamics. This is achieved with a single conditional encoder--decoder network with two output branches, one for parameter regression and one for trajectory reconstruction, further enhanced by a post-hoc refinement in the learned latent space.

\subsection{Problem Formulation and State Representation}

Given the open-system model in Eq.~\eqref{eq:gksl}, we formulate parameter estimation as the inverse reconstruction of the unknown physical parameters from experimentally accessible dynamical measurements. The parameter vector
\[
\boldsymbol{\theta}=
[J,\chi,\gamma,\gamma_m,\delta_{\mathrm{shift}},\Gamma_{\mathrm{flip}}]^{T} \in \mathbb{R}^6 
\]
contains the coherent interaction parameters $J$ and $\chi$, the Markovian relaxation and dephasing rates $\gamma$ and $\gamma_m$, and the parameters $\delta_{\mathrm{shift}}$ and $\Gamma_{\mathrm{flip}}$ describing stochastic frequency fluctuations. These parameters govern the intrinsic Hamiltonian in Eq.~\eqref{eq:intrinsic_hamiltonian}, the dissipative dynamics in Eqs.~\eqref{eq:jump_operators} and \eqref{eq:dephsasing}, and the random-telegraph-noise contribution in Eq.~\eqref{eq:rtn_hamiltonian}. The network predicts all six components in every experiment. In the static-shift experiments (Sections~\ref{sec:undriven}--\ref{sec:knn-finetuning} and \ref{sec:scaling_n_qubits}), $\Gamma_{\mathrm{flip}}$ does not enter the dynamics, and we report the four core parameters $(J,\chi,\gamma,\gamma_m)$; all six are reported for the DMN environment in Section~\ref{sec:dmn}.

Because the measured dynamics also depend on the initial preparation, the initial-state information is provided as an auxiliary input. We encode the preparation condition by a one-hot vector $\mathbf{s}$ identifying the initial-state manifold associated with the measured trajectory. The inverse problem can therefore be expressed as the conditional mapping
\[
(\mathbf{X},\mathbf{s}) \longrightarrow \boldsymbol{\theta},
\]
where $\mathbf{X}(t) \in \mathcal{M}_{T\times M}(\mathbb{R})$ denotes the measured dynamical trajectory matrix comprising $M$ expectation-value observables evaluated over $T$ temporal sampling points. The inference model thus learns the mapping from experimentally accessible dynamics to the physical parameters governing their evolution, conditioned on the initial preparation.

\subsection{Structural Identifiability and Parameter-to-Trajectory Mapping}

Reliable parameter reconstruction requires the parameter-to-observable mapping to contain sufficient information to distinguish different configurations of the physical parameter vector. In this subsection and in Appendix~\ref{app:parameter_identifiability}, we write $\mathbf{p}\equiv\boldsymbol{\theta}$ for the parameter vector and $\mathbf{p}^{*}$ for its ground-truth value. If substantially different parameter configurations produce nearly indistinguishable observable trajectories, the inverse problem becomes poorly identifiable, irrespective of the inference algorithm employed.

As an initial assessment of parameter distinguishability, we examine two-dimensional slices of the trajectory-based error landscape for selected parameter pairs $(p_i,p_j)$, while keeping all remaining parameters fixed at their ground-truth values $\mathbf{p}^*$. The corresponding trajectory discrepancy is quantified by

\begin{equation}
\mathcal{E}(p_i,p_j)
=
\frac{1}{N_{\mathrm{obs}} T}
\sum_{n=1}^{N_{\mathrm{obs}}}
\sum_{k=1}^{T}
\left[
y_n(\mathbf{p},t_k)
-
y_n(\mathbf{p}^{\ast},t_k)
\right]^2,
\label{eq:identifiability_loss}
\end{equation}
where $N_{\mathrm{obs}}$ denotes the number of experimentally accessible observables and $T$ is the number of sampled time points $t_k$. A well-localized minimum around $\mathbf{p}^*$ indicates that variations in the selected parameters produce distinguishable trajectories, whereas extended flat regions and shallow valleys suggest weak sensitivity and potential parameter degeneracies.

\begin{figure}[htb]
\centering
\includegraphics[width=0.4\columnwidth]{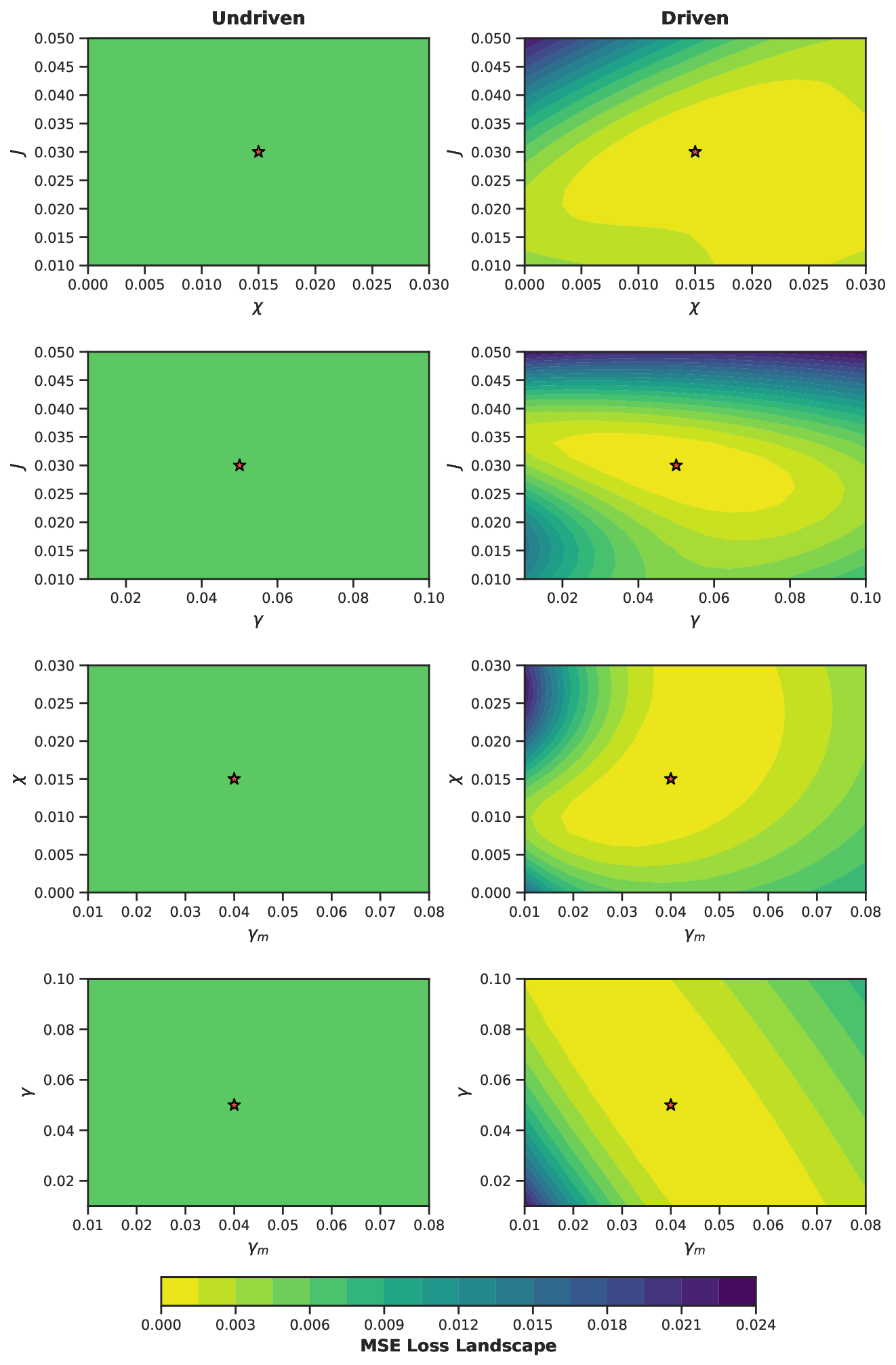}
\caption{Representative trajectory error landscapes $\mathcal{E}(p_i,p_j)$ for the ground-state preparation $|00\rangle$ across four parameter pairs: $(J,\chi)$, $(J,\gamma)$, $(\chi,\gamma_m)$, and $(\gamma,\gamma_m)$. The left and right columns correspond to the undriven and coherently driven regimes, respectively. The red stars indicate the ground-truth parameter configuration $\mathbf{p}^*$. The comparison illustrates the enhancement in parameter distinguishability induced by coherent driving.}
\label{fig:landscape_undriven_vs_driven}
\end{figure}

Figure~\ref{fig:landscape_undriven_vs_driven} provides a representative comparison for the ground-state preparation $|00\rangle$, considering four parameter combinations in the undriven and coherently driven regimes. In the absence of external driving ($\Omega=0$), the error landscapes exhibit predominantly flat structures, indicating that the corresponding free-evolution trajectories provide insufficient information to distinguish variations in the selected parameters. Introducing coherent driving ($\Omega_0/2\pi=0.2\,\mathrm{GHz}$), in contrast, produces well-localized minima centered around the ground-truth configuration, demonstrating a substantial enhancement in parameter distinguishability.

Although this example illustrates the effect of coherent driving for a single initial-state preparation, the identifiability properties also depend on the choice of initial state. Appendix~\ref{app:parameter_identifiability} therefore extends the analysis to all six parameter pairs and all four initial states, with and without driving, and relates the shape of the landscapes to the local sensitivity of the trajectories.

These observations highlight the importance of external coherent control in quantum system identification. Rather than merely modifying the system dynamics, the drive provides an additional means of enhancing the information encoded in observable trajectories, thereby establishing a more favorable basis for the subsequent neural-network-based parameter reconstruction.

\subsection{Joint Parameter Inference and Trajectory Reconstruction Network}

Rather than employing separate networks for parameter inversion and trajectory refinement, the proposed approach uses a single conditional encoder--decoder architecture, denoted by $\mathcal{N}_{\mathrm{joint}}$, to perform parameter estimation and trajectory reconstruction jointly. The central motivation for this design is that both tasks depend on the same underlying dynamical information. The encoder must therefore learn a representation that is simultaneously informative about the physical parameters governing the dynamics and sufficiently expressive to retain the temporal structure required for trajectory reconstruction. Jointly optimizing these objectives encourages the latent representation to capture physically meaningful dynamical features rather than relying solely on correlations that are useful for parameter regression.

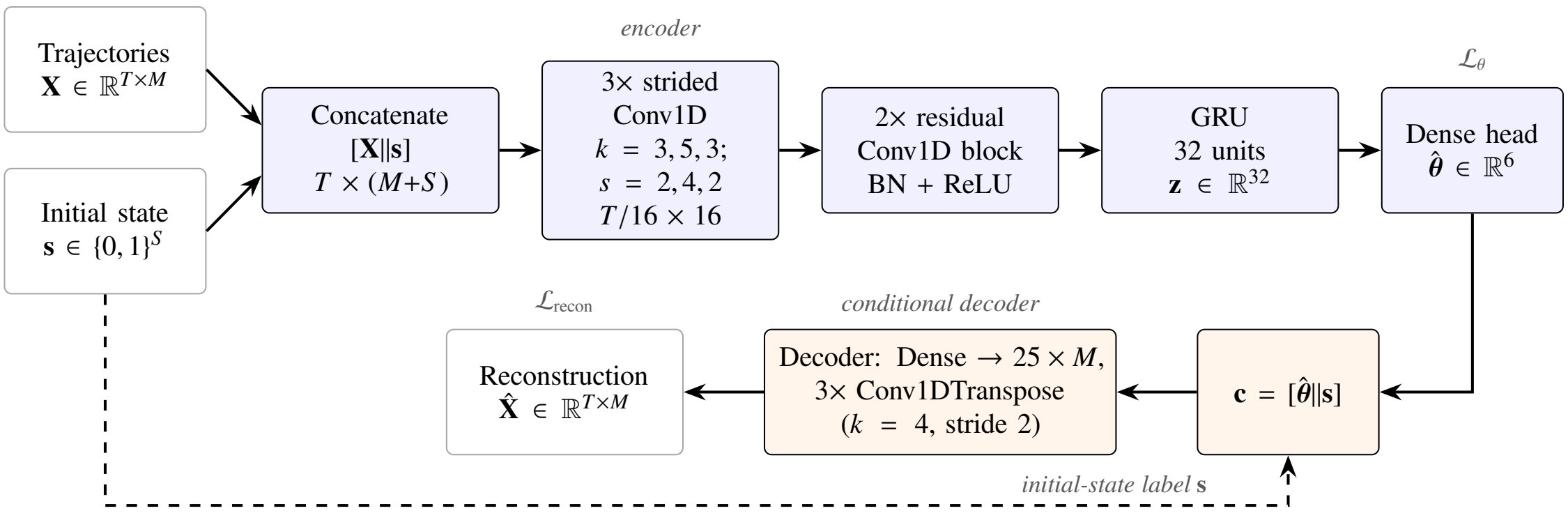
\begin{figure*}[tbp]
\centering
\resizebox{0.90\linewidth}{!}{%
\begin{tikzpicture}[
  font=\footnotesize,
  node distance=0.45cm and 0.42cm,
  box/.style={draw, rounded corners=2pt, align=center, minimum height=1.25cm, text width=2.15cm, inner sep=3pt, fill=white},
  enc/.style={box, fill=blue!6},
  dec/.style={box, fill=orange!8},
  io/.style={box, text width=1.8cm, draw=gray!70},
  arrow/.style={-{Stealth[length=2.2mm]}, thick},
  lbl/.style={font=\scriptsize\itshape, text=gray!70!black}
]
\node[io] (x) {Trajectories\\ $\mathbf{X}\in\mathbb{R}^{T\times M}$};
\node[io, below=0.35cm of x] (s) {Initial state\\ $\mathbf{s}\in\{0,1\}^{S}$};
\node[enc, anchor=west] (cat) at ($($(x.east)!0.5!(s.east)$)+(0.55,0)$) {Concatenate\\ $[\mathbf{X}\Vert\mathbf{s}]$\\ $T\times(M{+}S)$};
\node[enc, right=of cat] (cnn) {3$\times$ strided Conv1D\\ $k=3,5,3$; $s=2,4,2$\\ $T/16\times16$};
\node[enc, right=of cnn] (res) {2$\times$ residual\\ Conv1D block\\ BN + ReLU};
\node[enc, right=of res] (gru) {GRU\\ 32 units\\ $\mathbf{z}\in\mathbb{R}^{32}$};
\node[enc, right=of gru, text width=1.6cm] (head) {Dense head\\ $\hat{\boldsymbol{\theta}}\in\mathbb{R}^{6}$};
\node[dec, below=1.15cm of res, text width=3.3cm] (dec) {Decoder: Dense $\to$ $25\times M$,\\ 3$\times$ Conv1DTranspose\\ ($k=4$, stride 2)};
\node[io, left=0.8cm of dec, text width=2.15cm] (xhat) {Reconstruction\\ $\hat{\mathbf{X}}\in\mathbb{R}^{T\times M}$};
\node[dec, right=0.8cm of dec, text width=1.6cm] (cvec) {$\mathbf{c}=[\hat{\boldsymbol{\theta}}\Vert\mathbf{s}]$};
\draw[arrow] (x.east) -- ([yshift=2.5mm]cat.west);
\draw[arrow] (s.east) -- ([yshift=-2.5mm]cat.west);
\draw[arrow] (cat) -- (cnn);
\draw[arrow] (cnn) -- (res);
\draw[arrow] (res) -- (gru);
\draw[arrow] (gru) -- (head);
\draw[arrow] (head.south) |- (cvec.east);
\draw[arrow, dashed] (s.south) |- ($(dec.south)+(0,-0.5)$) -| (cvec.south) node[pos=0.25, above, lbl]{initial-state label $\mathbf{s}$};
\draw[arrow] (cvec) -- (dec);
\draw[arrow] (dec) -- (xhat);
\node[lbl, above=0.05cm of head] {$\mathcal{L}_{\theta}$};
\node[lbl, above=0.05cm of xhat] {$\mathcal{L}_{\mathrm{recon}}$};
\node[lbl, above=0.12cm of cnn] {encoder};
\node[lbl, above=0.05cm of dec] {conditional decoder};
\end{tikzpicture}%
}%

\caption{Conditional joint parameter-inference and trajectory-reconstruction architecture. The encoder (top row) concatenates the measured trajectories with the initial-state label, compresses them with strided convolutions and residual blocks, and summarizes them with a GRU into the latent vector $\mathbf{z}$, from which the parameters $\hat{\boldsymbol{\theta}}$ are regressed. The conditional decoder (bottom row) reconstructs the trajectories from $[\hat{\boldsymbol{\theta}}\Vert\mathbf{s}]$. The two loss terms are attached to $\hat{\boldsymbol{\theta}}$ and $\hat{\mathbf{X}}$.}
\label{fig:joint_architecture}
\end{figure*}

An overview of the proposed architecture is shown in Figure~\ref{fig:joint_architecture}. The model takes two inputs: the measured trajectory matrix $\mathbf{X}(t)\in\mathcal{M}_{T\times M}(\mathbb{R})$ and an initial-state conditioning vector $\mathbf{s}\in\mathbb{R}^{S}$. Here, $T$ is the number of temporal sampling points and $M$ is the number of measured observables. These inputs are combined to form a conditional feature representation, which is subsequently processed by three stages. First, a stack of strided one-dimensional convolutional layers performs local spatial-temporal feature extraction and temporal downsampling. Second, two residual convolutional blocks refine the resulting representation and increase its nonlinear expressive capacity. Third, a gated recurrent unit (GRU) aggregates information over the compressed temporal sequence and produces a low-dimensional latent representation $\mathbf{z}$. From this shared representation, the network predicts the physical parameter vector while simultaneously providing the information required for conditional trajectory reconstruction.

\subsubsection{Conditional Input Representation}

Both the measured trajectory $\mathbf{X}(t)$ and the preparation condition $\mathbf{s}$ are explicitly incorporated into the encoder, ensuring that the learned representation remains conditional on the initial-state manifold. Since $\mathbf{s}$ is fixed throughout a single dynamical evolution, it is replicated along the temporal dimension and concatenated with the measured observables according to
\begin{equation*}
\mathbf{X}_{\mathrm{cond}}
=
[\mathbf{X}\Vert\mathbf{s}]
\in\mathcal{M}_{T\times(M+S)}(\mathbb{R}),
\end{equation*}
where $S$ denotes the dimension of the conditioning vector $\mathbf{s}$. Thus, each temporal sample contains both the measured dynamical observables and the preparation information associated with that trajectory. This formulation allows the encoder to distinguish dynamical responses that may arise from identical physical parameters but different initial conditions.

\subsubsection{Hierarchical Temporal Feature Extraction}

Processing the full-resolution sequence directly with a recurrent layer is costly when $T$ is large, and neighboring time samples are strongly correlated. The encoder therefore first compresses the sequence with three strided one-dimensional convolutional layers, each with $C=16$ filters. The first and third layers use kernel size $3$ and stride $2$, and the intermediate layer uses kernel size $5$ and stride $4$:
\begin{equation}
\mathbf{H}_{l}
=
\mathrm{ReLU}
\left[
\mathrm{BN}
\left(
\mathrm{Conv1D}_{l}
(\mathbf{H}_{l-1})
\right)
\right],
\qquad
\mathbf{H}_{0} = \mathbf{X}_{\mathrm{cond}},
\label{eq:conv_block}
\end{equation}
where BN denotes batch normalization. Downsampling through strided convolutions rather than pooling lets the network learn which temporal structure to retain \cite{Ayachi2020Strided}. Together, the three layers reduce the sequence length by a factor of $16$ while enlarging the receptive field, so that features ranging from fast coherent oscillations to slow relaxation and dephasing envelopes are captured.

\subsubsection{Residual Feature Refinement}

The compressed feature maps are refined by two one-dimensional residual blocks \cite{He2016deep},
\begin{equation}
\mathbf{H}_{\mathrm{out}}
=
\mathrm{ReLU}
\left(
F(\mathbf{H}_{\mathrm{in}})
+
\mathbf{H}_{\mathrm{in}}
\right),
\end{equation}
where $F(\cdot)$ consists of two convolutions with batch normalization and ReLU activation. The identity shortcut lets each block learn a correction to its input and stabilizes optimization.

\subsubsection{Latent Temporal Encoding and Parameter Regression}

The physical parameters are encoded in features that extend over the whole observation interval, such as oscillation frequencies, damping envelopes, and long-time behavior. To integrate information across the full sequence, the refined features $\mathbf{H}=\{\mathbf{h}_1,\ldots,\mathbf{h}_{T'}\}$, where $T'$ is the reduced temporal dimension, are passed to a gated recurrent unit (GRU) with $32$ hidden units \cite{Husken2003},
\begin{align}
\mathbf{r}_t &=
\sigma\!\left(
\mathbf{W}_r\mathbf{h}_t+
\mathbf{U}_r\mathbf{z}_{t-1}+
\mathbf{b}_r
\right),\\
\mathbf{u}_t &=
\sigma\!\left(
\mathbf{W}_u\mathbf{h}_t+
\mathbf{U}_u\mathbf{z}_{t-1}+
\mathbf{b}_u
\right),\\
\tilde{\mathbf{z}}_t
&=
\tanh\!\left(
\mathbf{W}_h\mathbf{h}_t+
\mathbf{U}_h
(\mathbf{r}_t\odot\mathbf{z}_{t-1})
+
\mathbf{b}_h
\right),\\
\mathbf{z}_t
&=
(1-\mathbf{u}_t)\odot\mathbf{z}_{t-1}
+
\mathbf{u}_t\odot\tilde{\mathbf{z}}_t,
\end{align}
where $\mathbf{r}_t$ and $\mathbf{u}_t$ are the reset and update gates, $\tilde{\mathbf{z}}_t$ is the candidate hidden state, $\mathbf{W}$, $\mathbf{U}$ and $\mathbf{b}$ are learnable weights and biases, $\sigma(\cdot)$ is the logistic sigmoid, and $\odot$ denotes the element-wise product. The gates let the GRU retain information over timescales much longer than the receptive field of the convolutional layers. The final hidden state is taken as the latent representation of the whole trajectory, $\mathbf{z}=\mathbf{z}_{T'}\in\mathbb{R}^{32}$.

A fully connected regression head then maps the latent vector to the parameters,
\begin{equation}
\hat{\boldsymbol{\theta}}
=
f_{\theta}(\mathbf{z}).
\end{equation}
Because all parameters are inferred from the same representation, the model can exploit correlations between Hamiltonian and environmental parameters when these are reflected in the dynamics.

\subsubsection{Conditional Trajectory Reconstruction}

The reconstruction branch requires the inferred parameters, together with the known initial state, to be sufficient to reproduce the observed evolution:
\[
\hat{\mathbf{X}}
=
\mathcal{N}_{\mathrm{recon}}
(
\hat{\boldsymbol{\theta}},
\mathbf{s}
).
\]
Conditioning on $\mathbf{s}$ is essential because identical parameters yield distinct trajectories for different initial states. The decoder input $\mathbf{c}=[\hat{\boldsymbol{\theta}}\Vert\mathbf{s}]$, with $\hat{\boldsymbol{\theta}}$ in standardized units, is projected by a fully connected layer with ReLU activation and reshaped into a coarse temporal feature map $\mathbf{F}_0 \in \mathcal{M}_{L_0\times M}(\mathbb{R})$ with $L_0=T/8=25$. Three one-dimensional transposed convolutions (kernel size $4$, stride $2$, $M$ channels) then upsample it to the full resolution,
\begin{equation}
\mathbf{F}_{k+1}
=
\mathrm{ReLU}
\left[
\mathrm{Conv1DTranspose}_{k}
(
\mathbf{F}_{k}
)
\right].
\end{equation}
where the ReLU is omitted in the last layer, giving $\hat{\mathbf{X}} \in \mathcal{M}_{T\times M}(\mathbb{R})$.

Unlike a standard autoencoder, the reconstruction does not pass through an unconstrained latent code but through the inferred physical parameters. Parameter estimates that achieve a low regression error but are inconsistent with the observed trajectory are therefore penalized, so the reconstruction branch acts as a dynamical regularizer that keeps the inverse mapping compatible with the forward dynamics.

\subsection{Joint Optimization Objective}
The network is trained on the multi-task objective
\[
\mathcal{L}_{\mathrm{total}} = \mathcal{L}_{\theta} + \lambda_{\mathrm{recon}} \mathcal{L}_{\mathrm{recon}},
\qquad
\lambda_{\mathrm{recon}} = 0.5,
\]
where, for a batch of size $B$,
\[
\mathcal{L}_{\theta} = \frac{1}{B} \sum_{b=1}^{B} \left\| \hat{\boldsymbol{\theta}}_b - \boldsymbol{\theta}_b \right\|_2^2,
\qquad
\mathcal{L}_{\mathrm{recon}} = \frac{1}{B} \sum_{b=1}^{B} \left\| \hat{\mathbf{X}}_b - \mathbf{X}_b \right\|_F^2
\]
are the mean squared errors of the parameters and of the reconstructed trajectories. The parameters enter the loss in standardized form (zero mean and unit variance over the training set), so that all six components contribute on an equal footing, whereas the trajectories are used as measured expectation values in $[-1,1]$.

\subsection{State-Stratified Latent Manifold Refinement}
\label{sec:knn-explained}

Inverse models can exhibit increased uncertainty where the forward map is weakly identifiable, for example due to measurement noise, local parameter degeneracies, or sparse coverage of the parameter space. To address this without additional optimization at inference time, we apply a post-hoc $k$-nearest-neighbor (kNN) refinement in the latent space of the inverse network. The underlying assumption is that nearby latent representations correspond to similar dynamical responses and therefore provide a meaningful local prior on the physical parameters.

For an input trajectory-state pair $(\mathbf{X}^{*},\mathbf{s}^{*})$, the inverse network produces both a direct parameter estimate and a latent representation,
\begin{equation}
\hat{\boldsymbol{\theta}}_{\mathrm{raw}}^{*}
=
\mathcal{N}_{\theta}(\mathbf{X}^{*},\mathbf{s}^{*}),
\qquad
\mathbf{z}^{*}
=
\mathcal{N}_{\mathrm{latent}}(\mathbf{X}^{*},\mathbf{s}^{*})
\in\mathbb{R}^{d_{\mathrm{latent}}}.
\end{equation}

A latent database is constructed from the training set, where each embedding is associated with its initial-state sector and corresponding ground-truth parameters. Since different initial states can induce distinct dynamical response manifolds, neighborhood selection is first restricted to the same state sector as the query. The candidate set is therefore

\begin{equation}
\mathcal{D}_{\mathbf{s}^{*}}
=
\left\{
(\mathbf{z}_j,\boldsymbol{\theta}_j)
\in
\mathcal{D}_{\mathrm{train}}
\;\middle|\;
\operatorname{argmax}(\mathbf{s}_j)
=
\operatorname{argmax}(\mathbf{s}^{*})
\right\}.
\end{equation}

Within this state-conditioned subset, latent similarity is measured by the Euclidean distance between latent vectors standardized component-wise with the mean and standard deviation of the training database,

\begin{equation}
d(\mathbf{z}^{*},\mathbf{z}_j)
=
\left\|
\mathbf{z}^{*}-\mathbf{z}_j
\right\|_2.
\end{equation}

Only the $K$ nearest samples satisfying a maximum distance threshold $d_{\mathrm{max}}$ are retained,

\begin{equation}
\mathcal{K}^{*}
=
\left\{
j\in\operatorname{topK}
\left(-d(\mathbf{z}^{*},\mathbf{z}_j)\right)
\;\middle|\;
d(\mathbf{z}^{*},\mathbf{z}_j)
\leq d_{\mathrm{max}}
\right\}.
\end{equation}

The distance threshold provides an explicit locality constraint: if the query lies outside the region represented by the training distribution, distant samples are not used to construct the correction. This limits the method's reliance on extrapolation in latent space.

The parameters associated with the valid neighbors are combined using inverse-distance weighting,

\begin{equation}
\boldsymbol{\theta}_{\mathrm{neighbor}}^{*}
=
\sum_{j\in\mathcal{K}^{*}}
w_j\boldsymbol{\theta}_j,
\end{equation}

with

\begin{equation}
w_j
=
\frac{
\left(d(\mathbf{z}^{*},\mathbf{z}_j)+\epsilon\right)^{-1}
}{
\displaystyle
\sum_{l\in\mathcal{K}^{*}}
\left(d(\mathbf{z}^{*},\mathbf{z}_l)+\epsilon\right)^{-1}
}.
\end{equation}

The resulting estimate represents a local, non-parametric prior derived from the empirical distribution of physically valid training trajectories. Importantly, the correction is performed in latent space rather than directly in parameter space, allowing the nonlinear geometry learned by the inverse network to determine which training examples are considered locally relevant.

The final estimate combines the network prediction with the local manifold estimate,

\begin{equation}
\boldsymbol{\theta}_{\mathrm{refined}}^{*}
=
(1-\alpha)
\hat{\boldsymbol{\theta}}_{\mathrm{raw}}^{*}
+
\alpha
\boldsymbol{\theta}_{\mathrm{neighbor}}^{*},
\end{equation}

where $\alpha\in[0,1]$ controls the relative contribution of the neural prediction and the local manifold prior. Thus, $\alpha=0$ recovers the original inverse model, $\alpha=1$ corresponds to pure neighbor averaging, and increasing $\alpha$ increases the influence of the latent-neighborhood correction. We use $K=7$ neighbors, a distance threshold $d_{\max}=2$ (in units of the standardized latent coordinates), and $\epsilon=10^{-5}$ in all experiments. If no training sample lies within $d_{\max}$, the raw network prediction is returned. The neighbor parameters $\boldsymbol{\theta}_j$ are taken in physical units.

The refinement does not modify the trained network or require additional optimization; it only regularizes predictions toward nearby training solutions.

\section{Experimental Setup}
\label{sec:sec5}

We evaluate parameter-estimation accuracy, trajectory-reconstruction fidelity, and computational cost on synthetic benchmark data. This section describes the data-generation protocol, the simulated environments, and the training setup.

\subsection{Dataset Generation}

Because high-throughput experimental time traces with known ground-truth parameters are not available, the training and benchmark datasets are generated by integrating the Lindblad master equation with the \texttt{mesolve} solver of QuTiP~5 \cite{qutip5}.

\subsubsection{Parameter Sampling Strategy}

To span a physically realistic parameter regime representative of superconducting quantum processing units (QPUs), system parameters are sampled from bounded uniform continuous distributions. The coherent parameters \(J\), \(\chi\), \(\Delta_i\), and \(\Omega\) are expressed as angular frequencies, quoted in units of \(2\pi\times\mathrm{GHz}\). The rates \(\gamma\), \(\gamma_m\), and \(\Gamma_{\mathrm{flip}}\) are given in \(\mathrm{ns}^{-1}\), while \(\delta_{\mathrm{shift}}\) is expressed in \(\mathrm{rad\,ns}^{-1}\). Accordingly, all parameter estimation errors reported in Section~\ref{sec:sec6} are expressed in the same units, with the errors in \(J\) and \(\chi\) reported in \(\mathrm{rad\,ns}^{-1}\).

The system parameters are independently sampled according to the following ranges:
\begin{align*}
J/2\pi &\sim \mathcal{U}(0.01,0.05)\ \mathrm{GHz}, &
\chi/2\pi &\sim \mathcal{U}(0,0.03)\ \mathrm{GHz},\\
\gamma &\sim \mathcal{U}(0.01,0.10)\ \mathrm{ns}^{-1}, &
\gamma_m &\sim \mathcal{U}(0.01,0.08)\ \mathrm{ns}^{-1},\\
\delta_{\mathrm{shift}} &\sim \mathcal{U}(0.02,0.12)\ \mathrm{rad\,ns}^{-1}, &
\Gamma_{\mathrm{flip}} &\sim \mathcal{U}(0.10,0.80)\ \mathrm{ns}^{-1}.
\end{align*}

The relaxation and dephasing rates correspond approximately to coherence timescales of $T_1\approx10$--$100\,\mathrm{ns}$ and $T_{\phi}\approx12.5$--$100\,\mathrm{ns}$, respectively. In addition to the global parameters, local qubit frequency variations are introduced through site-dependent detunings sampled as
\[
\Delta_i\sim\mathcal{N}(0,0.02^2)\,\mathrm{GHz},
\]
which model fabrication-induced frequency disorder and local deviations from resonance.

The parameters $\delta_{\mathrm{shift}}$ and $\Gamma_{\mathrm{flip}}$ characterize the dichromatic Markovian noise environment. The parameter $\delta_{\mathrm{shift}}$ corresponds to a deterministic frequency shift and therefore produces measurable modifications of the coherent oscillation frequencies and phases. Consequently, its influence on the observable trajectories can be directly analyzed and is discussed in the corresponding noise-analysis subsection.

In contrast, $\Gamma_{\mathrm{flip}}$ describes the rate of stochastic bit-flip events generated by the Markovian noise process. Since individual flip events occur randomly, the realization of the noise trajectory is not uniquely determined by the rate parameter itself. Therefore, $\Gamma_{\mathrm{flip}}$ is not directly identifiable from a single stochastic trajectory without additional ensemble averaging. For this reason, its contribution is treated primarily as a statistical noise parameter rather than a directly observable dynamical feature.

\subsubsection{Initial States, Drive Protocols, and Measurement Channels}

Because the forward map $\mathbf{p}\to\mathbf{y}(\mathbf{p},t)$ depends on the initial condition, training on a single preparation would restrict the learned inverse map to a narrow region of the $2^N$-dimensional Hilbert space. We therefore use four initial states that emphasize population relaxation, coherent dynamics, spatial inhomogeneity, and phase accumulation (Table~\ref{tab:initial_states}).

\begin{table*}[htb]
\centering
\footnotesize
\caption{Initial states $\rho(0)=|\psi\rangle\langle\psi|$ used for trajectory generation.}
\label{tab:initial_states}
\begin{tabular}{@{}lll@{}}
\toprule
\textbf{State} & \textbf{Definition} & \textbf{Physical role} \\
\midrule
Ground state & $|0\rangle^{\otimes N}$ &
Relaxation fixed point \\
Fully excited state & $|1\rangle^{\otimes N}$ &
Multi-excitation relaxation pathways \\
Single-flip state & $|1\,0\,1\cdots1\rangle$ (qubit 2 in $|0\rangle$) &
Spatial inhomogeneity and site sensitivity \\
Coherent product state &
$|+\rangle^{\otimes N}$,
$|+\rangle=\tfrac{1}{\sqrt{2}}(|0\rangle+|1\rangle)$ &
Transverse dynamics, phase accumulation, dephasing \\
\bottomrule
\end{tabular}
\end{table*}

Three control conditions are considered: undriven evolution ($\Omega(t)=0$), continuous driving ($\Omega(t)=\Omega_0$ throughout the window), and partial driving, in which a rectangular pulse with $\Omega(t)=\Omega_0$ is applied during the first $12.5\%$, $25\%$, or $50\%$ of the window and the remaining evolution is undriven (Section~\ref{sec:partial_drive}). The drive amplitude is $\Omega_0/2\pi=0.2\,\mathrm{GHz}$ in all driven experiments.

\paragraph{Projection channels and measurement representation}
To emulate experimentally accessible measurements, density-matrix
trajectories are projected onto selected observables. For a measurement
operator $\hat{P}_m$,
\begin{equation}
\mathcal{E}_m(t)
=
\mathrm{Tr}\!\left[\hat{P}_m\bar{\rho}(t)\right].
\label{eq:projection}
\end{equation}

We consider three measurement sets with increasing informational content,
referred to in Section~\ref{sec:sec6} as the \emph{minimal}, \emph{standard}, and
\emph{tomography} protocols. The minimal protocol uses local populations,
\begin{equation}
\mathcal{P}_{\mathrm{local}}
=
\left\{\sigma_z^{(i)}\right\}_{i=1}^{N},
\end{equation}
providing $N$ channels. The local Pauli representation,
\begin{equation}
\mathcal{P}_{\mathrm{Pauli}}
=
\left\{
\sigma_x^{(i)},\sigma_y^{(i)},\sigma_z^{(i)}
\right\}_{i=1}^{N},
\end{equation}
defines the standard protocol with $3N$ channels and resolves both longitudinal and transverse
single-qubit dynamics. Finally, the tomography protocol adds
nearest-neighbor correlations,
\begin{equation}
\mathcal{P}_{\mathrm{tom}}
=
\left\{
\sigma_x^{(i)},\sigma_y^{(i)},\sigma_z^{(i)}
\right\}_{i=1}^{N}
\cup
\left\{
\sigma_x^{(i)}\sigma_x^{(i+1)},
\sigma_y^{(i)}\sigma_y^{(i+1)},
\sigma_z^{(i)}\sigma_z^{(i+1)}
\right\}_{i=1}^{N-1},
\label{eq:tomography_set}
\end{equation}
for a total of $3N+3(N-1)$ channels. Note that this set does not constitute full state tomography, which would require all $4^N-1$ Pauli strings. These correlation observables capture
spatial correlations induced by inter-qubit interactions and can therefore
provide additional information about coupling parameters such as $J$ and
$\chi$. Together, the three measurement sets form a hierarchy from compact
population readout to correlation-resolved system characterization.

\paragraph{Dataset size, time grid, and readout noise}
Each dataset, generated separately for every system size, drive condition, measurement protocol, and environment, contains $N_{\mathrm{total}}=10{,}000$ trajectories. Each trajectory is assigned one of the four initial states uniformly at random. The dynamics are evaluated at $T=200$ equally spaced times over the window $t\in[0,20]\,\mathrm{ns}$ ($\Delta t\approx0.1\,\mathrm{ns}$).To model finite measurement precision and readout imperfections, Gaussian noise is added to the projected signals before training:
\begin{equation*}
\begin{aligned}
\tilde{\mathcal{E}}_m(t)
&=
\mathcal{E}_m(t)+\eta_m(t),\\
\eta_m(t)
&\sim
\mathcal{N}(0,\sigma_{\mathrm{noise}}^2),\\
\sigma_{\mathrm{noise}}
&\in [0.01,0.05].
\end{aligned}
\label{eq:measurement_noise}
\end{equation*}

\subsection{Implementation Details}

The network is implemented in TensorFlow/Keras and trained with the Adam optimizer (learning rate $10^{-3}$, batch size $64$) for $40$ epochs with $\lambda_{\mathrm{recon}}=0.5$. The first $80\%$ of each dataset is used for training and the remaining $20\%$ is held out. Since the samples are generated independently in random order, this is equivalent to a random split. The held-out split is used to monitor the loss during training and to compute all metrics in Section~\ref{sec:sec6}; no early stopping or model selection is performed on it. Simulations were run with QuTiP on the CPU, and training and inference on a Google Colab GPU runtime with $12\,\mathrm{GB}$ of RAM.

\section{Experimental Results}
\label{sec:sec6}

We begin with a two-qubit system and assess predictive accuracy across the four initial states and the three measurement protocols, first without driving (Section~\ref{sec:undriven}), then under full (Section~\ref{sec:driven}) and partial driving (Section~\ref{sec:partial_drive}). We then evaluate the latent-space kNN refinement (Section~\ref{sec:knn-finetuning}), the DMN environment (Section~\ref{sec:dmn}), and chains of up to seven qubits (Section~\ref{sec:scaling_n_qubits}).

\subsection{Undriven System Performance}
\label{sec:undriven}

We first evaluate the predictive performance of the undriven two-qubit system for four representative initial states, $|++\rangle$, $|00\rangle$, $|10\rangle$, and $|11\rangle$. The purpose of this comparison is to determine how the initial quantum state influences the observability of the Hamiltonian and dissipative parameters, and to assess how this observability changes with the measurement protocol.

\begin{figure}[tbp]
    \centering
    \includegraphics[width=0.7\linewidth]{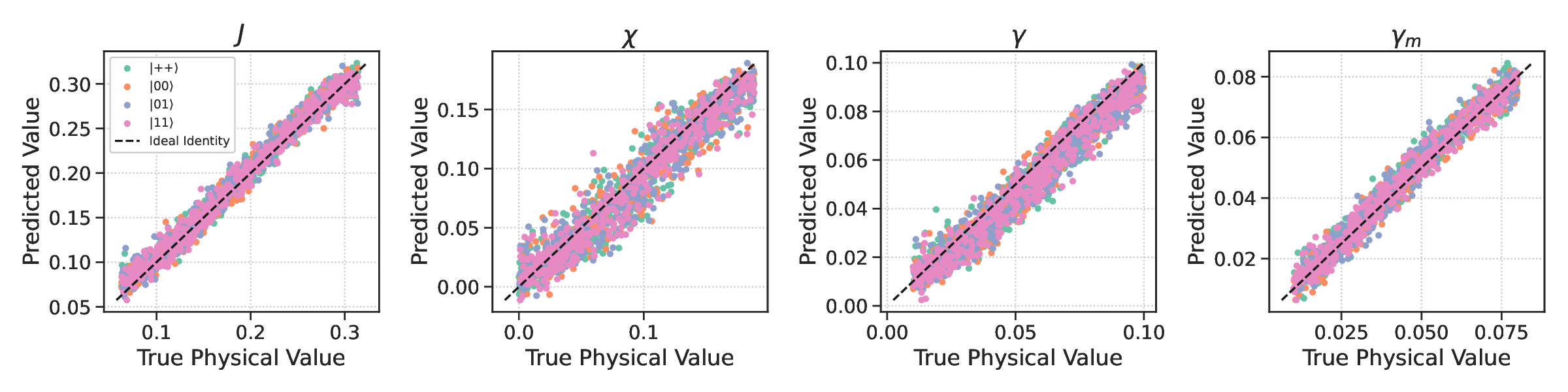}
    \caption{Comparison of the true and predicted values of the model parameters $J$, $\chi$, $\gamma$, and $\gamma_m$ for the undriven two-qubit system across different initial states using the standard measurement protocol. The diagonal line represents perfect agreement between the true and predicted values.}
    \label{fig:undriven_traces}
\end{figure}

Table~\ref{tab:undriven_r2_stratified} summarizes the prediction errors for the minimal, standard, and tomography measurement protocols. Figure~\ref{fig:undriven_traces} provides the corresponding comparison between the true and predicted parameter values. The results show a strong dependence on the initial state: different states selectively activate different physical processes, and therefore provide different amounts of information about the underlying parameters.

\begin{table*}[htb]
\footnotesize
\centering
\caption{Parameter prediction errors (MAE, RMSE, and $R^2$) across all four initial states for the minimal, standard, and tomography measurement protocols in the undriven two-qubit system. Negative $R^2$ values indicate predictions worse than the mean of the targets.}
\label{tab:undriven_r2_stratified}
\begin{tabular}{llccc | ccc | ccc}
\toprule
& & \multicolumn{3}{c}{\textbf{Minimal}} & \multicolumn{3}{c}{\textbf{Standard}} & \multicolumn{3}{c}{\textbf{Tomography}} \\
\textbf{State} & \textbf{Param.} & \textbf{MAE} & \textbf{RMSE} & \textbf{$R^2$} & \textbf{MAE} & \textbf{RMSE} & \textbf{$R^2$} & \textbf{MAE} & \textbf{RMSE} & \textbf{$R^2$} \\
\midrule
\multirow{4}{*}{$|++\rangle$} 
& $J$         & 0.0049 & 0.0064 &  0.9919 & 0.0087 & 0.0105 &  0.9788 & 0.0133 & 0.0154 &  0.9576 \\
& $\chi$      & 0.0470 & 0.0550 & -0.0188 & 0.0063 & 0.0082 &  0.9777 & 0.0065 & 0.0083 &  0.9761 \\
& $\gamma$    & 0.0021 & 0.0025 &  0.9906 & 0.0021 & 0.0029 &  0.9873 & 0.0037 & 0.0044 &  0.9711 \\
& $\gamma_m$  & 0.0027 & 0.0037 &  0.9683 & 0.0024 & 0.0030 &  0.9777 & 0.0022 & 0.0028 &  0.9807 \\
\midrule
\multirow{4}{*}{$|00\rangle$} 
& $J$         & 0.0633 & 0.0733 & -0.0030 & 0.0622 & 0.0717 & -0.0028 & 0.0670 & 0.0762 & -0.0012 \\
& $\chi$      & 0.0455 & 0.0532 & -0.0008 & 0.0461 & 0.0537 & -0.0061 & 0.0471 & 0.0547 & -0.0164 \\
& $\gamma$    & 0.0216 & 0.0251 & -0.0037 & 0.0222 & 0.0256 & -0.0029 & 0.0221 & 0.0257 &  0.0013 \\
& $\gamma_m$  & 0.0172 & 0.0201 & -0.0006 & 0.0176 & 0.0202 & -0.0011 & 0.0180 & 0.0208 & -0.0038 \\
\midrule
\multirow{4}{*}{$|10\rangle$} 
& $J$         & 0.0046 & 0.0059 &  0.9938 & 0.0110 & 0.0119 &  0.9731 & 0.0101 & 0.0114 &  0.9750 \\
& $\chi$      & 0.0479 & 0.0557 & -0.0472 & 0.0461 & 0.0540 & -0.0113 & 0.0469 & 0.0550 & -0.0198 \\
& $\gamma$    & 0.0012 & 0.0016 &  0.9957 & 0.0017 & 0.0022 &  0.9936 & 0.0017 & 0.0023 &  0.9923 \\
& $\gamma_m$  & 0.0028 & 0.0041 &  0.9604 & 0.0038 & 0.0052 &  0.9315 & 0.0016 & 0.0021 &  0.9891 \\
\midrule
\multirow{4}{*}{$|11\rangle$} 
& $J$         & 0.0599 & 0.0708 & -0.0067 & 0.0617 & 0.0713 & -0.0139 & 0.0623 & 0.0720 & -0.0039 \\
& $\chi$      & 0.0486 & 0.0563 & -0.0342 & 0.0487 & 0.0560 &  0.0025 & 0.0466 & 0.0544 & -0.0050 \\
& $\gamma$    & 0.0010 & 0.0011 &  0.9981 & 0.0010 & 0.0012 &  0.9978 & 0.0008 & 0.0011 &  0.9984 \\
& $\gamma_m$  & 0.0171 & 0.0199 & -0.0024 & 0.0172 & 0.0199 & -0.0021 & 0.0177 & 0.0203 &  0.0003 \\
\bottomrule
\end{tabular}%
\end{table*}

\subsubsection{Effect of the Initial State}

The state $|++\rangle$ provides the most comprehensive dynamical information of the four initial states considered. Its initial coherences allow both coherent and dissipative processes to contribute to the observed evolution. As a result, several parameters can be inferred accurately even from a relatively small measurement set. With the minimal protocol, the coupling strength $J$ and relaxation rate $\gamma$ are already predicted with high accuracy, achieving $R^2=0.9919$ and $R^2=0.9906$, respectively. The measurement set is, however, insufficient to identify the nonlinear interaction parameter $\chi$, for which $R^2=-0.0188$. This poor performance indicates that the effect of $\chi$ is primarily encoded in phase information that is not adequately resolved by the minimal observables.

The addition of Pauli-basis measurements substantially improves the prediction of $\chi$, increasing its $R^2$ from $-0.0188$ to $0.9777$. At the same time, the other parameters remain well predicted. Moving from the standard protocol to the tomography protocol provides only a small additional improvement, and in some cases slightly reduces the prediction accuracy. This suggests that the standard measurement protocol already captures most of the information relevant for parameter estimation in this initial state.

The state $|00\rangle$ exhibits the opposite behavior. Both interaction terms in Eq.~\eqref{eq:intrinsic_hamiltonian} conserve the total excitation number, so $|00\rangle$ and $|11\rangle$ are eigenstates of $H_0$ and the undriven coherent dynamics cannot move them. Since $|00\rangle$ is moreover the fixed point of relaxation and is insensitive to dephasing, the system remains in its initial state, resulting in essentially no observable dynamical variation. This is reflected in the nearly flat trajectories shown in Fig.~\ref{fig:undriven_reconstruction}. Since the relevant coherent and dissipative processes are not sufficiently activated, there is little information available from which to distinguish the model parameters. Consequently, the prediction performance for $|00\rangle$ remains poor across all three measurement protocols. The $R^2$ values are approximately zero or negative for all parameters, and increasing the measurement complexity does not resolve this limitation. This result emphasizes that measurement richness alone cannot compensate for an uninformative initial state: the system must first be driven into a regime where the parameters leave distinguishable signatures in the dynamics.

The single-excitation state $|10\rangle$ provides a more selective form of observability. Because the system initially contains one excitation, coherent excitation exchange directly probes the coupling strength $J$. This is reflected in the excellent prediction of $J$, with the minimal protocol already achieving $R^2=0.9938$. The dissipative parameters are also estimated reliably because relaxation directly modifies the population of the single excitation. In particular, $\gamma$ reaches $R^2=0.9957$ using minimal measurements. The prediction of $\gamma_m$ benefits more strongly from the additional measurement information, reaching $R^2=0.9891$ under the tomography protocol.

In contrast, $\chi$ remains poorly identifiable for this initial state. Its $R^2$ values remain close to zero or negative across all three protocols. This is expected from symmetry: within the single-excitation subspace $\{|01\rangle,|10\rangle\}$, the $\sigma_z\sigma_z$ term takes the same value $-\chi$ on both basis states and therefore only contributes a global phase, which leaves all expectation values unchanged.

Finally, the state $|11\rangle$ predominantly exposes the dissipative dynamics. Starting with two excitations produces a pronounced relaxation signal, making $\gamma$ particularly easy to identify. Relaxation populates $|01\rangle$ and $|10\rangle$ incoherently and, for equal rates, symmetrically, and such a mixture is nearly invariant under the exchange interaction, so the coherent parameters leave little imprint. Indeed, $\gamma$ achieves $R^2\approx0.998$ for all three measurement protocols, indicating that its effect is robustly encoded in the measured dynamics. The same initial state provides substantially less information about the coherent interaction parameters. Both $J$ and $\chi$ remain essentially unidentifiable, with $R^2$ values close to zero or negative. The second dissipative parameter, $\gamma_m$, is also difficult to distinguish from the dominant relaxation dynamics. Thus, while $|11\rangle$ is highly informative about $\gamma$, it is not sufficient on its own to disentangle the complete set of model parameters.

\subsubsection{Trajectory Reconstruction}

\begin{figure}[tbp]
    \centering
    \includegraphics[width=0.95\linewidth]{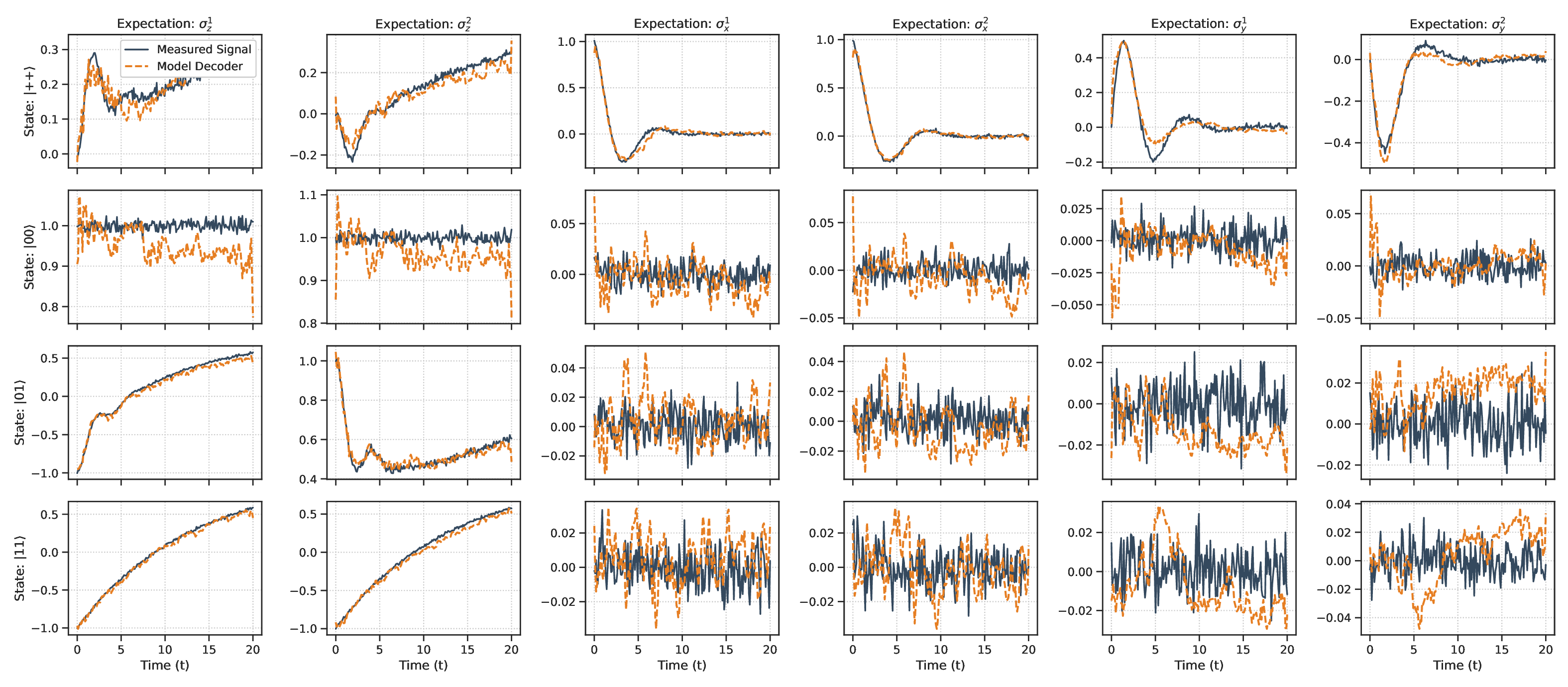}
    \caption{Reconstruction of the quantum-state dynamics across the Pauli bases for the undriven two-qubit system. The reconstructed expectation values illustrate the temporal evolution captured by the measurement protocols and the components of the dynamics that contribute to parameter identification.}
    \label{fig:undriven_reconstruction}
\end{figure}

Figure~\ref{fig:undriven_reconstruction} shows the reconstructed Pauli expectation values. Initial states that activate pronounced coherent or dissipative dynamics also produce strongly varying observables, whereas the evolution from $|00\rangle$ is stationary. The state-dependent accuracy in Table~\ref{tab:undriven_r2_stratified} therefore reflects the information content of the measured dynamics rather than a limitation of the regression model.

\subsubsection{Summary}

Without driving, parameter observability depends strongly on the initial state and much less on the measurement protocol. Each state selectively reveals particular processes: $|10\rangle$ exposes the exchange coupling, $|11\rangle$ the relaxation rate, and $|++\rangle$ the broadest set of parameters, whereas $|00\rangle$ reveals none, consistent with the flat identifiability landscape in Fig.~\ref{fig:landscape_undriven_vs_driven}. The small gain from the standard to the tomography protocol indicates that single-qubit Pauli measurements offer a good balance between measurement cost and identifiability.

\subsection{Driven System Performance}
\label{sec:driven}

\begin{figure}[tbp]
    \centering
    \includegraphics[width=0.7\linewidth]{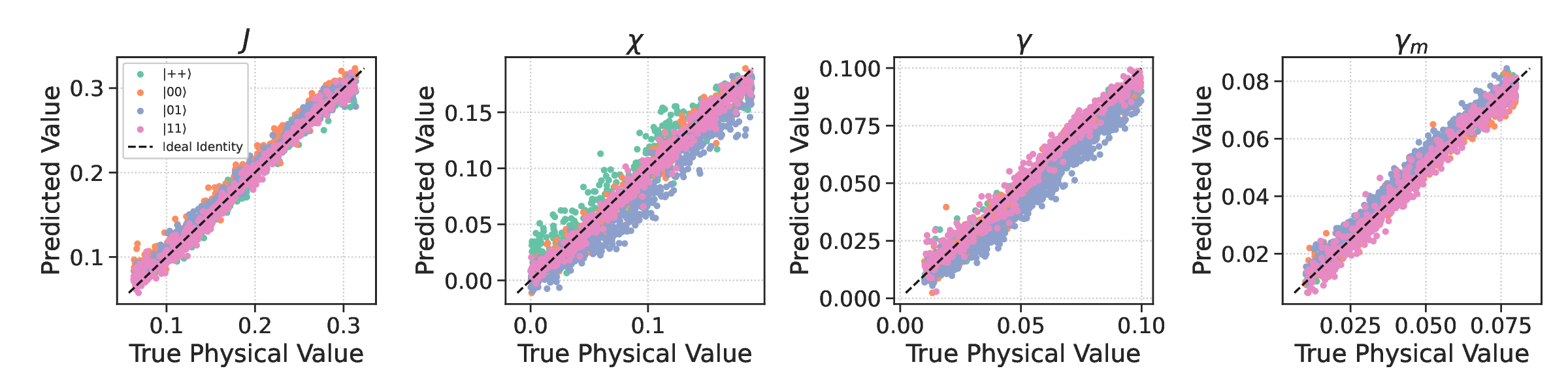}
    \caption{Comparison of the true and predicted values of the model parameters $J$, $\chi$, $\gamma$, and $\gamma_m$ for the driven two-qubit system across different initial states using the standard measurement protocol. The diagonal line represents perfect agreement between the true and predicted values. The external drive generates informative dynamics for all initial states.}
    \label{fig:driven_traces}
\end{figure}

An external drive changes the identification problem by actively exciting the dynamics: the driven evolution continuously generates population transfer and phase accumulation, so that all Hamiltonian and dissipative parameters leave measurable signatures in the trajectories. As shown in Table~\ref{tab:driven_r2_stratified} and Fig.~\ref{fig:driven_traces}, all four initial states now provide useful information about all four parameters. 

\begin{table*}[htb]
\centering
\footnotesize
\caption{Parameter prediction errors (MAE, RMSE, and $R^2$) across all four initial states for the minimal, standard, and tomography measurement protocols in the driven two-qubit system.}
\label{tab:driven_r2_stratified}
\begin{tabular}{llccc | ccc | ccc}
\toprule
& & \multicolumn{3}{c}{\textbf{Minimal}} & \multicolumn{3}{c}{\textbf{Standard}} & \multicolumn{3}{c}{\textbf{Tomography}} \\
\textbf{State} & \textbf{Param.} & \textbf{MAE} & \textbf{RMSE} & \textbf{$R^2$} & \textbf{MAE} & \textbf{RMSE} & \textbf{$R^2$} & \textbf{MAE} & \textbf{RMSE} & \textbf{$R^2$} \\
\midrule
\multirow{4}{*}{$|++\rangle$} 
& $J$         & 0.0118 & 0.0147 & 0.9564 & 0.0105 & 0.0130 & 0.9670 & 0.0084 & 0.0106 & 0.9797 \\
& $\chi$      & 0.0155 & 0.0197 & 0.8636 & 0.0178 & 0.0220 & 0.8328 & 0.0165 & 0.0188 & 0.8832 \\
& $\gamma$    & 0.0052 & 0.0065 & 0.9364 & 0.0035 & 0.0044 & 0.9709 & 0.0083 & 0.0091 & 0.8788 \\
& $\gamma_m$  & 0.0027 & 0.0034 & 0.9699 & 0.0019 & 0.0025 & 0.9855 & 0.0019 & 0.0026 & 0.9839 \\

\midrule
\multirow{4}{*}{$|00\rangle$} 
& $J$         & 0.0082 & 0.0103 & 0.9794 & 0.0085 & 0.0107 & 0.9768 & 0.0075 & 0.0096 & 0.9811 \\
& $\chi$      & 0.0163 & 0.0205 & 0.8584 & 0.0163 & 0.0185 & 0.8847 & 0.0069 & 0.0089 & 0.9730 \\
& $\gamma$    & 0.0122 & 0.0145 & 0.6930 & 0.0091 & 0.0099 & 0.8468 & 0.0081 & 0.0090 & 0.8789 \\
& $\gamma_m$  & 0.0036 & 0.0044 & 0.9525 & 0.0024 & 0.0030 & 0.9771 & 0.0020 & 0.0027 & 0.9815 \\

\midrule
\multirow{4}{*}{$|10\rangle$} 
& $J$         & 0.0083 & 0.0105 & 0.9797 & 0.0060 & 0.0077 & 0.9885 & 0.0102 & 0.0120 & 0.9724 \\
& $\chi$      & 0.0158 & 0.0202 & 0.8630 & 0.0078 & 0.0100 & 0.9664 & 0.0081 & 0.0103 & 0.9624 \\
& $\gamma$    & 0.0062 & 0.0078 & 0.9097 & 0.0107 & 0.0113 & 0.8142 & 0.0034 & 0.0042 & 0.9748 \\
& $\gamma_m$  & 0.0028 & 0.0035 & 0.9720 & 0.0019 & 0.0025 & 0.9854 & 0.0021 & 0.0027 & 0.9829 \\

\midrule
\multirow{4}{*}{$|11\rangle$} 
& $J$         & 0.0089 & 0.0110 & 0.9767 & 0.0081 & 0.0110 & 0.9752 & 0.0108 & 0.0130 & 0.9667 \\
& $\chi$      & 0.0138 & 0.0188 & 0.8845 & 0.0090 & 0.0116 & 0.9543 & 0.0065 & 0.0084 & 0.9753 \\
& $\gamma$    & 0.0064 & 0.0077 & 0.9143 & 0.0052 & 0.0062 & 0.9445 & 0.0066 & 0.0075 & 0.9155 \\
& $\gamma_m$  & 0.0029 & 0.0037 & 0.9664 & 0.0023 & 0.0029 & 0.9800 & 0.0020 & 0.0026 & 0.9812 \\
\bottomrule
\end{tabular}%
\end{table*}

From the results, it can be noted that even with the minimal protocol, $R^2>0.95$ for $J$ and $\gamma_m$ for every initial state. The interaction $\chi$, which was unidentifiable from $|10\rangle$ and $|11\rangle$ without driving, now reaches $R^2=0.9664$ and $0.9543$, respectively, with the standard protocol, indicating that the drive-generated coherences expose phase-sensitive information absent from the undriven trajectories. The largest change occurs for $|00\rangle$: the drive displaces the system from its stationary configuration, and the flat identifiability landscape becomes well localized (Fig.~\ref{fig:landscape_undriven_vs_driven}).

\begin{figure}[tbp]
\centering
\includegraphics[width=0.95\linewidth]{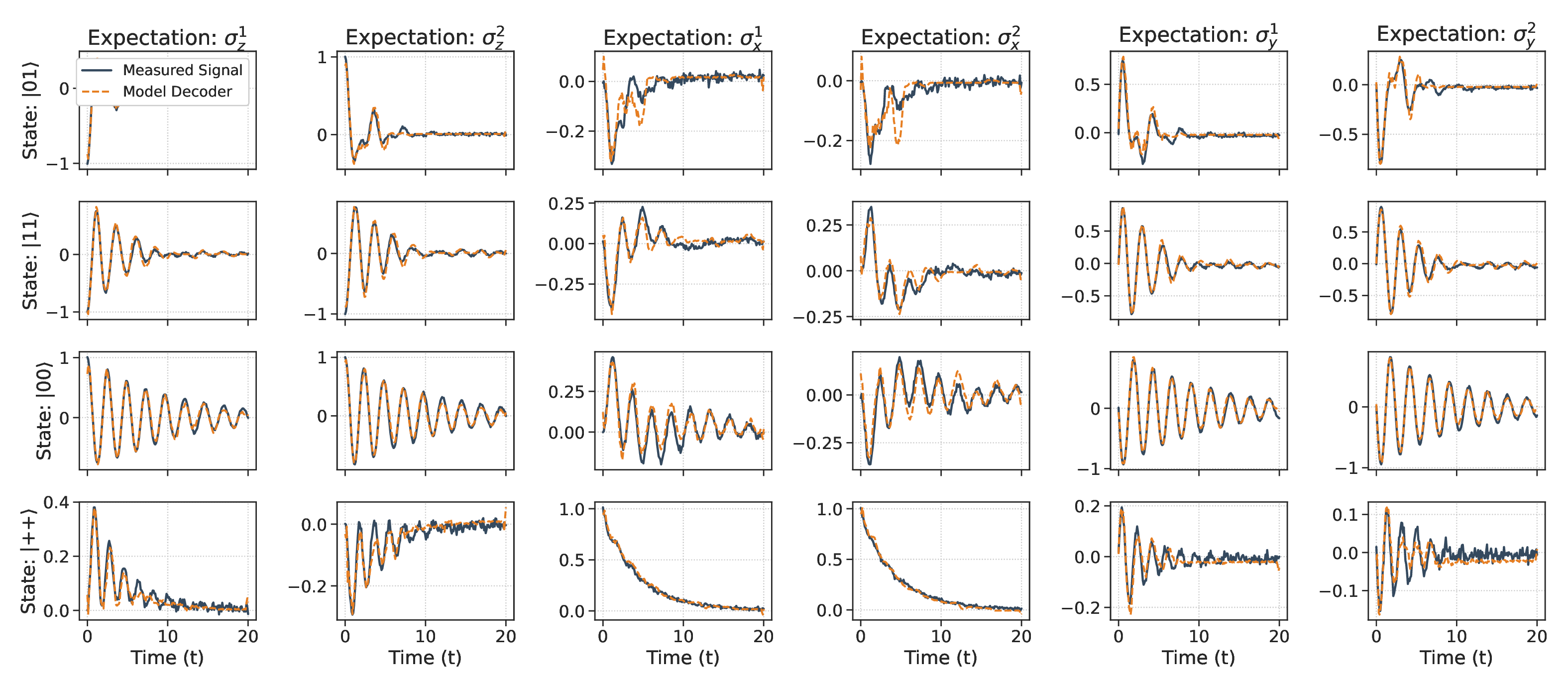}
\caption{Reconstruction of the quantum state traces across all Pauli bases for the driven two-qubit system, illustrating the continuous excitation and accurate tracking of the system dynamics under external control.}
\label{fig:driven_reconstruction}
\end{figure}

These improvements follow from the multiple dynamical signatures that the drive generates simultaneously (Fig.~\ref{fig:driven_reconstruction}): population transfer probes the exchange coupling $J$, drive-induced coherences make $\chi$ observable through phase-dependent dynamics, and repeated population redistribution and decay expose $\gamma$ and $\gamma_m$. Because the drive generates these dynamics during the evolution, the experiment depends less on preparing a particular informative initial state.

The standard protocol generally improves on the minimal one, particularly for $\chi$ and the dissipative rates, and the tomography protocol further improves selected parameters, most notably $\chi$ for $|00\rangle$ ($R^2=0.9730$ versus $0.8847$). Overall, however, the gain from adding correlation measurements is modest compared with the gain from introducing the drive. Coherent driving is therefore a more effective route to identifiability than richer measurements, and the standard Pauli-basis protocol offers a practical balance between experimental cost and accuracy.

\subsection{Partial Drive}
\label{sec:partial_drive}

The undriven and fully driven cases are two limiting regimes. We now ask how much driving is actually required, i.e.\ how quickly useful information emerges once the system is perturbed. We consider drives covering $12.5\%$, $25\%$, and $50\%$ of the observation window, with the remainder of the evolution undriven (Table~\ref{tab:partial_drive_all}).

It can be seen that even a short drive produces a disproportionately large improvement. The $12.5\%$ configuration already gives strong performance for all four initial states and all four parameters, and the state-averaged $R^2$ rises from $0.24$--$0.74$ without driving to above $0.96$ for every parameter (Table~\ref{tab:aggregated_results}). The main role of the drive is therefore not to add information continuously throughout the window, but to move the system out of a dynamically restricted regime in which different parameter values produce nearly identical trajectories.

\begin{table*}[htb]
\centering
\footnotesize
\caption{Parameter prediction errors (MAE, RMSE, and $R^2$) across all four initial states for the $12.5\%$, $25\%$, and $50\%$ partial drive configurations of the two-qubit system, standard measurement protocol.}
\label{tab:partial_drive_all}
\begin{tabular}{llccc | ccc | ccc}
\toprule
& & \multicolumn{3}{c}{\textbf{12.5\% Drive}} & \multicolumn{3}{c}{\textbf{25\% Drive}} & \multicolumn{3}{c}{\textbf{50\% Drive}} \\
\textbf{State} & \textbf{Param.} & \textbf{MAE} & \textbf{RMSE} & \textbf{$R^2$} & \textbf{MAE} & \textbf{RMSE} & \textbf{$R^2$} & \textbf{MAE} & \textbf{RMSE} & \textbf{$R^2$} \\
\midrule
\multirow{4}{*}{$|++\rangle$} 
& $J$         & 0.0081 & 0.0104 & 0.9796 & 0.0105 & 0.0124 & 0.9692 & 0.0073 & 0.0092 & 0.9838 \\
& $\chi$      & 0.0074 & 0.0099 & 0.9677 & 0.0072 & 0.0093 & 0.9724 & 0.0102 & 0.0136 & 0.9378 \\
& $\gamma$    & 0.0023 & 0.0034 & 0.9839 & 0.0021 & 0.0030 & 0.9866 & 0.0022 & 0.0033 & 0.9845 \\
& $\gamma_m$  & 0.0023 & 0.0028 & 0.9814 & 0.0069 & 0.0092 & 0.9012 & 0.0020 & 0.0025 & 0.9847 \\
\midrule
\multirow{4}{*}{$|00\rangle$} 
& $J$         & 0.0125 & 0.0150 & 0.9568 & 0.0090 & 0.0111 & 0.9763 & 0.0071 & 0.0091 & 0.9851 \\
& $\chi$      & 0.0065 & 0.0081 & 0.9782 & 0.0069 & 0.0088 & 0.9763 & 0.0071 & 0.0088 & 0.9726 \\
& $\gamma$    & 0.0038 & 0.0052 & 0.9620 & 0.0046 & 0.0056 & 0.9530 & 0.0025 & 0.0034 & 0.9823 \\
& $\gamma_m$  & 0.0021 & 0.0026 & 0.9817 & 0.0116 & 0.0132 & 0.7873 & 0.0027 & 0.0034 & 0.9702 \\
\midrule
\multirow{4}{*}{$|10\rangle$} 
& $J$         & 0.0065 & 0.0081 & 0.9872 & 0.0065 & 0.0084 & 0.9858 & 0.0066 & 0.0085 & 0.9860 \\
& $\chi$      & 0.0100 & 0.0128 & 0.9447 & 0.0077 & 0.0104 & 0.9635 & 0.0081 & 0.0106 & 0.9610 \\
& $\gamma$    & 0.0019 & 0.0024 & 0.9910 & 0.0027 & 0.0034 & 0.9825 & 0.0020 & 0.0029 & 0.9882 \\
& $\gamma_m$  & 0.0023 & 0.0030 & 0.9776 & 0.0096 & 0.0115 & 0.8455 & 0.0021 & 0.0027 & 0.9824 \\
\midrule
\multirow{4}{*}{$|11\rangle$} 
& $J$         & 0.0147 & 0.0172 & 0.9453 & 0.0073 & 0.0092 & 0.9832 & 0.0076 & 0.0097 & 0.9820 \\
& $\chi$      & 0.0076 & 0.0097 & 0.9684 & 0.0070 & 0.0090 & 0.9729 & 0.0094 & 0.0113 & 0.9562 \\
& $\gamma$    & 0.0017 & 0.0023 & 0.9923 & 0.0021 & 0.0028 & 0.9884 & 0.0025 & 0.0033 & 0.9846 \\
& $\gamma_m$  & 0.0023 & 0.0029 & 0.9797 & 0.0051 & 0.0065 & 0.9508 & 0.0022 & 0.0029 & 0.9784 \\
\bottomrule
\end{tabular}%
\end{table*}

However, once this informative regime is reached, longer driving changes the performance much less, and not monotonically. The clearest example is $\gamma_m$, whose accuracy drops noticeably at $25\%$ for $|00\rangle$ and $|10\rangle$ but recovers at $12.5\%$ and $50\%$; similar but weaker variations occur for $\chi$. Additional driving changes which features dominate the measurement record, and since different parameters are encoded in different features, a drive interval that benefits one parameter need not benefit another.

\begin{figure}[tbp]
    \centering
    \includegraphics[width=0.8\linewidth]{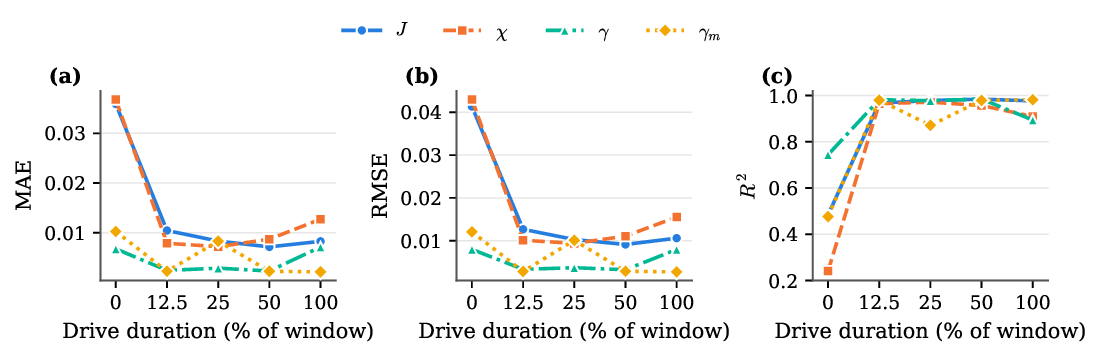}
    \caption{State-averaged (a) MAE, (b) RMSE, and (c) $R^2$ of the four core parameters as a function of the drive duration, for the two-qubit system with the standard protocol (data of Table~\ref{tab:aggregated_results}; durations shown at equal spacing). Most of the benefit of driving is obtained with the shortest drive, beyond which the changes are small and parameter dependent.}
    \label{fig:aggregated}
\end{figure}

Table~\ref{tab:aggregated_results} and Fig.~\ref{fig:aggregated} extend this analysis to drive durations from $0\%$ to $100\%$, averaged over the four initial states, which are approximately equally represented in the evaluation set.

\begin{table}[htb]
\centering
\footnotesize
\caption{Aggregated parameter prediction errors (mean MAE, RMSE, and $R^2$ across all four initial states) for the standard measurement protocol across increasing drive durations from $0\%$ to $100\%$. The $0\%$ and $100\%$ rows are the state averages of Tables~\ref{tab:undriven_r2_stratified} and \ref{tab:driven_r2_stratified} (standard protocol), and the remaining rows those of Table~\ref{tab:partial_drive_all}.}
\label{tab:aggregated_results}
\begin{tabular}{llccc}
\toprule
\textbf{Drive} & \textbf{Param.} & \textbf{MAE} & \textbf{RMSE} & \textbf{$R^2$} \\
\midrule
\multirow{4}{*}{$0\%$}
& $J$         & 0.0359 & 0.0413 & 0.4838 \\
& $\chi$      & 0.0368 & 0.0430 & 0.2407 \\
& $\gamma$    & 0.0067 & 0.0080 & 0.7440 \\
& $\gamma_m$  & 0.0103 & 0.0121 & 0.4765 \\
\midrule
\multirow{4}{*}{$12.5\%$}
& $J$         & 0.0104 & 0.0127 & 0.9672 \\
& $\chi$      & 0.0079 & 0.0101 & 0.9647 \\
& $\gamma$    & 0.0024 & 0.0033 & 0.9823 \\
& $\gamma_m$  & 0.0022 & 0.0028 & 0.9801 \\
\midrule
\multirow{4}{*}{$25\%$}
& $J$         & 0.0083 & 0.0103 & 0.9786 \\
& $\chi$      & 0.0072 & 0.0094 & 0.9713 \\
& $\gamma$    & 0.0029 & 0.0037 & 0.9776 \\
& $\gamma_m$  & 0.0083 & 0.0101 & 0.8712 \\
\midrule
\multirow{4}{*}{$50\%$}
& $J$         & 0.0072 & 0.0091 & 0.9842 \\
& $\chi$      & 0.0087 & 0.0111 & 0.9569 \\
& $\gamma$    & 0.0023 & 0.0032 & 0.9849 \\
& $\gamma_m$  & 0.0023 & 0.0029 & 0.9789 \\
\midrule
\multirow{4}{*}{$100\%$}
& $J$         & 0.0083 & 0.0106 & 0.9769 \\
& $\chi$      & 0.0127 & 0.0155 & 0.9096 \\
& $\gamma$    & 0.0071 & 0.0080 & 0.8941 \\
& $\gamma_m$  & 0.0021 & 0.0027 & 0.9820 \\
\bottomrule
\end{tabular}
\end{table}

The aggregated curves show three regimes: a weakly informative regime without driving, a sharp improvement once a short drive is introduced, and a plateau beyond $12.5\%$ in which the $25\%$, $50\%$, and $100\%$ configurations differ only modestly. Full-duration driving does not uniformly outperform shorter drives; for $\chi$ and $\gamma$ it is clearly worse than the $12.5\%$ and $50\%$ configurations ($R^2_\gamma=0.894$ versus $0.982$ and $0.985$).

From these results, we can conclute that robust parameter estimation does not require continuous driving. Where driving carries a cost, such as additional control hardware time, heating, or experimental complexity, one can choose a drive that is just long enough to generate informative dynamics. Once sufficient temporal structure has been introduced, additional control yields diminishing and parameter-dependent returns.

\subsection{Latent-Space kNN Refinement}
\label{sec:knn-finetuning}

The neural network establishes the primary global parameter estimate by learning a nonlinear mapping from measured temporal dynamics to the physical parameter vector $\boldsymbol{\theta}$. Because global regression tends to smooth localized variations, residual errors persist in regions of high parameter sensitivity. To reduce these errors without retraining, we apply the weighted kNN refinement in the latent space described in Section~\ref{sec:knn-explained}. We use the continuously driven two-qubit system with the standard protocol, i.e.\ the network of Table~\ref{tab:driven_r2_stratified}.

This hybrid strategy relies on the neural network in two ways. First, the network defines the latent space in which neighbors are searched; without it, nearest neighbors would have to be found directly in trajectory space. Second, neighbor averaging alone cannot produce estimates outside the convex hull of the training parameters, whereas the network prediction can. The network therefore provides the global mapping, while the kNN step exploits local structure in the learned representation.

\subsubsection{Effect of the Blending Factor}

To determine the appropriate contribution of the neighbor estimate, we compute the parameter-wise and mean RMSE for $\alpha \in [0, 1]$ in increments of $0.05$ (Table~\ref{tab:knn_blend_sweep}). Moderate blending yields a clear gain: the mean RMSE decreases from $0.0095$ at $\alpha=0$ (network only) to a minimum of $0.0080$ at $\alpha=0.50$, a $16.4\%$ relative improvement. The minimum forms a broad plateau over $\alpha \in [0.45, 0.60]$, so the result is not sensitive to the precise choice of $\alpha$.

\begin{table}[tbp]
\centering
\footnotesize
\caption{Parameter-specific RMSE, computed over all held-out samples irrespective of the initial state, and relative improvement of the mean RMSE as a function of the blending parameter $\alpha$ for the continuously driven two-qubit system (standard protocol).}
\label{tab:knn_blend_sweep}
\begin{tabular}{ccccccc}
\toprule
\textbf{$\alpha$} &
\textbf{$J$} &
\textbf{$\chi$} &
\textbf{$\gamma$} &
\textbf{$\gamma_m$} &
\textbf{Mean} &
\textbf{Imp.} \\
\midrule
0.00 & 0.0108 & 0.0163 & 0.0084 & 0.0027 & 0.0095 & 0.0\% \\
0.05 & 0.0105 & 0.0158 & 0.0081 & 0.0027 & 0.0093 & 2.9\% \\
0.10 & 0.0103 & 0.0154 & 0.0077 & 0.0027 & 0.0090 & 5.5\% \\
0.15 & 0.0101 & 0.0150 & 0.0074 & 0.0026 & 0.0088 & 7.9\% \\
0.20 & 0.0099 & 0.0146 & 0.0071 & 0.0026 & 0.0086 & 10.0\% \\
0.25 & 0.0099 & 0.0143 & 0.0068 & 0.0026 & 0.0084 & 11.9\% \\
0.30 & 0.0098 & 0.0140 & 0.0066 & 0.0027 & 0.0083 & 13.4\% \\
0.35 & 0.0098 & 0.0138 & 0.0063 & 0.0027 & 0.0081 & 14.6\% \\
0.40 & 0.0099 & 0.0135 & 0.0061 & 0.0027 & 0.0081 & 15.6\% \\
0.45 & 0.0100 & 0.0134 & 0.0059 & 0.0028 & 0.0080 & 16.1\% \\
0.50 & 0.0101 & 0.0132 & 0.0058 & 0.0028 & 0.0080 & 16.4\% \\
\midrule
0.55 & 0.0103 & 0.0131 & 0.0056 & 0.0029 & 0.0080 & 16.3\% \\
0.60 & 0.0105 & 0.0131 & 0.0055 & 0.0030 & 0.0080 & 15.9\% \\
0.65 & 0.0108 & 0.0131 & 0.0054 & 0.0031 & 0.0081 & 15.1\% \\
0.70 & 0.0111 & 0.0132 & 0.0054 & 0.0032 & 0.0082 & 14.0\% \\
0.75 & 0.0114 & 0.0133 & 0.0054 & 0.0033 & 0.0083 & 12.5\% \\
0.80 & 0.0118 & 0.0134 & 0.0055 & 0.0034 & 0.0085 & 10.8\% \\
0.85 & 0.0122 & 0.0136 & 0.0055 & 0.0035 & 0.0087 & 8.8\% \\
0.90 & 0.0126 & 0.0139 & 0.0056 & 0.0036 & 0.0089 & 6.5\% \\
0.95 & 0.0130 & 0.0141 & 0.0058 & 0.0037 & 0.0092 & 3.9\% \\
1.00 & 0.0135 & 0.0144 & 0.0060 & 0.0038 & 0.0094 & 1.1\% \\
\bottomrule
\end{tabular}
\end{table}

\begin{figure}[htb]
    \centering
    \includegraphics[width=0.7\linewidth]{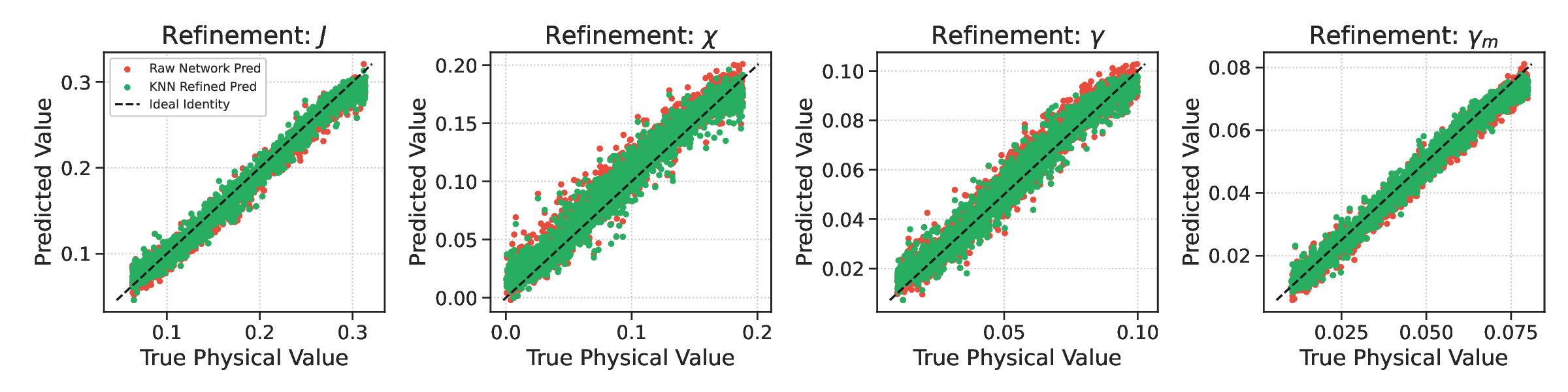}
    \caption{Comparison of parameter predictions before and after kNN
    refinement. Refined estimates incorporate local neighborhood structure,
    systematically tightening predictions around ground-truth targets.}
    \label{fig:knn_performance_comparison}
\end{figure}

The optimal blending differs between parameters. For the relaxation rate $\gamma$, the RMSE decreases steadily up to $\alpha\approx0.7$, and even pure neighbor averaging ($\alpha=1$) outperforms the network alone. For the exchange coupling $J$ and the dephasing rate $\gamma_m$, the optimum lies at small to intermediate weights ($\alpha\approx0.15$--$0.35$), and the error increases for larger $\alpha$, presumably because neighbor averaging biases estimates in sparsely sampled regions. Figure~\ref{fig:knn_performance_comparison} shows that the refined estimates are more tightly concentrated around the ground-truth values.

\subsubsection{Effect on Trajectory Reconstruction}

\begin{figure}[htb]
    \centering
    \includegraphics[width=\linewidth]{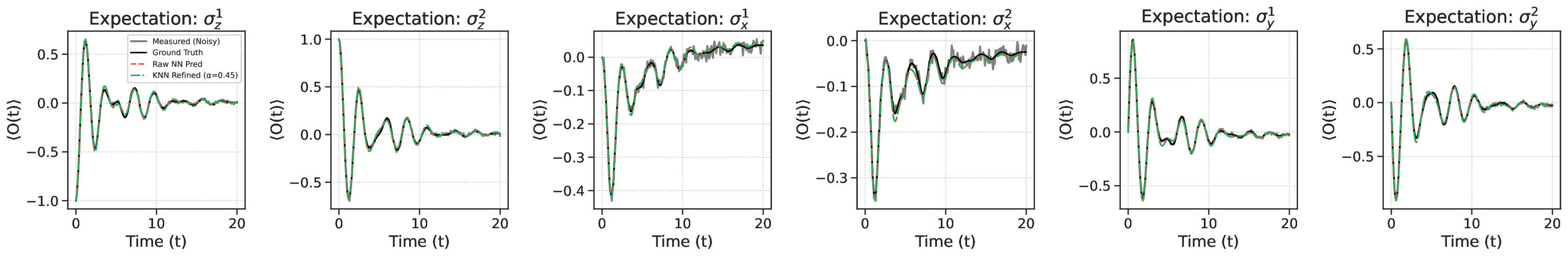}
    \caption{Representative reconstruction comparison for a randomly selected
    sample. NN-only and kNN-refined trajectories track identical macro-dynamics,
    with the refinement correcting residual amplitude mismatch.}
    \label{fig:knn-reconstruction}
\end{figure}

To check that the parameter refinement also yields consistent dynamics, Fig.~\ref{fig:knn-reconstruction} compares trajectories decoded from the raw and refined parameters with the ground-truth measurements.

Both reconstructions follow the same overall dynamics, with the refined parameters reducing small residual amplitude mismatches. The kNN step therefore acts as a local correction to the network prediction rather than replacing it. In each subsequent configuration, $\alpha$ is selected by the same sweep, i.e.\ as the value that minimizes the mean RMSE on the held-out split.

\subsection{Dichromatic Markovian Noise Environment}
\label{sec:dmn}

We next evaluate the framework in the DMN environment (Case~II in Section~\ref{sec:system_model}), in which the coherent evolution and Markovian dissipation are supplemented by the random telegraph frequency shift of Eq.~\eqref{eq:rtn_hamiltonian}. In addition to the core parameters $J, \chi, \gamma, \gamma_m$, the shift amplitude $\delta_{\mathrm{shift}}$ and the switching rate $\Gamma_{\mathrm{flip}}$ of the telegraph process now affect the dynamics, and all six parameters are reported.

\subsubsection{Baseline Identifiability and Parity Assessment}

The raw network predictions fall into two groups: well-resolved coherent and dissipative rates, and poorly constrained noise parameters. As detailed in Table~\ref{tab:dmn_preknn_stratified}, the exchange coupling $J$ and the rates $\gamma$ and $\gamma_m$ are recovered accurately ($R^2 > 0.93$ for all initial states), with only $\chi$ showing a moderate state dependence ($R^2$ from $0.850$ for $|++\rangle$ to $0.965$ for $|10\rangle$). Among the noise parameters, the shift amplitude $\delta_{\mathrm{shift}}$ is captured moderately well ($R^2 \approx 0.64$--$0.82$), whereas $\Gamma_{\mathrm{flip}}$ is not identifiable, with near-zero or negative $R^2$ for all preparations, as anticipated in Section~\ref{sec:sec5}.

\begin{table}[tbp]
\centering
\footnotesize
\caption{Neural-network parameter prediction errors in the DMN environment before kNN refinement, stratified by initial state and parameter.}
\label{tab:dmn_preknn_stratified}
\begin{tabular}{llccc}
\toprule
\textbf{State} & \textbf{Parameter} & \textbf{MAE} & \textbf{RMSE} & \textbf{$R^2$} \\
\midrule
\multirow{6}{*}{$|++\rangle$}
& $J$ & 0.0089 & 0.0115 & 0.9745 \\
& $\chi$ & 0.0152 & 0.0195 & 0.8499 \\
& $\gamma$ & 0.0028 & 0.0036 & 0.9817 \\
& $\gamma_m$ & 0.0016 & 0.0021 & 0.9896 \\
& $\Gamma_{\mathrm{flip}}$ & 0.1784 & 0.2042 & -0.0037 \\
& $\delta_{\mathrm{shift}}$ & 0.0128 & 0.0165 & 0.6771 \\
\midrule
\multirow{6}{*}{$|00\rangle$}
& $J$ & 0.0079 & 0.0101 & 0.9797 \\
& $\chi$ & 0.0084 & 0.0106 & 0.9603 \\
& $\gamma$ & 0.0033 & 0.0045 & 0.9695 \\
& $\gamma_m$ & 0.0027 & 0.0034 & 0.9728 \\
& $\Gamma_{\mathrm{flip}}$ & 0.1764 & 0.2054 & -0.0217 \\
& $\delta_{\mathrm{shift}}$ & 0.0095 & 0.0128 & 0.8150 \\
\midrule
\multirow{6}{*}{$|10\rangle$}
& $J$ & 0.0063 & 0.0081 & 0.9873 \\
& $\chi$ & 0.0082 & 0.0102 & 0.9650 \\
& $\gamma$ & 0.0030 & 0.0041 & 0.9768 \\
& $\gamma_m$ & 0.0030 & 0.0038 & 0.9645 \\
& $\Gamma_{\mathrm{flip}}$ & 0.1792 & 0.2074 & -0.0093 \\
& $\delta_{\mathrm{shift}}$ & 0.0138 & 0.0169 & 0.6441 \\
\midrule
\multirow{6}{*}{$|11\rangle$}
& $J$ & 0.0109 & 0.0134 & 0.9643 \\
& $\chi$ & 0.0139 & 0.0170 & 0.9038 \\
& $\gamma$ & 0.0054 & 0.0067 & 0.9351 \\
& $\gamma_m$ & 0.0027 & 0.0034 & 0.9726 \\
& $\Gamma_{\mathrm{flip}}$ & 0.1777 & 0.2037 & 0.0060 \\
& $\delta_{\mathrm{shift}}$ & 0.0104 & 0.0127 & 0.8027 \\
\bottomrule
\end{tabular}
\end{table}

\begin{figure}[tbp]
\centering
\includegraphics[width=0.7\linewidth]{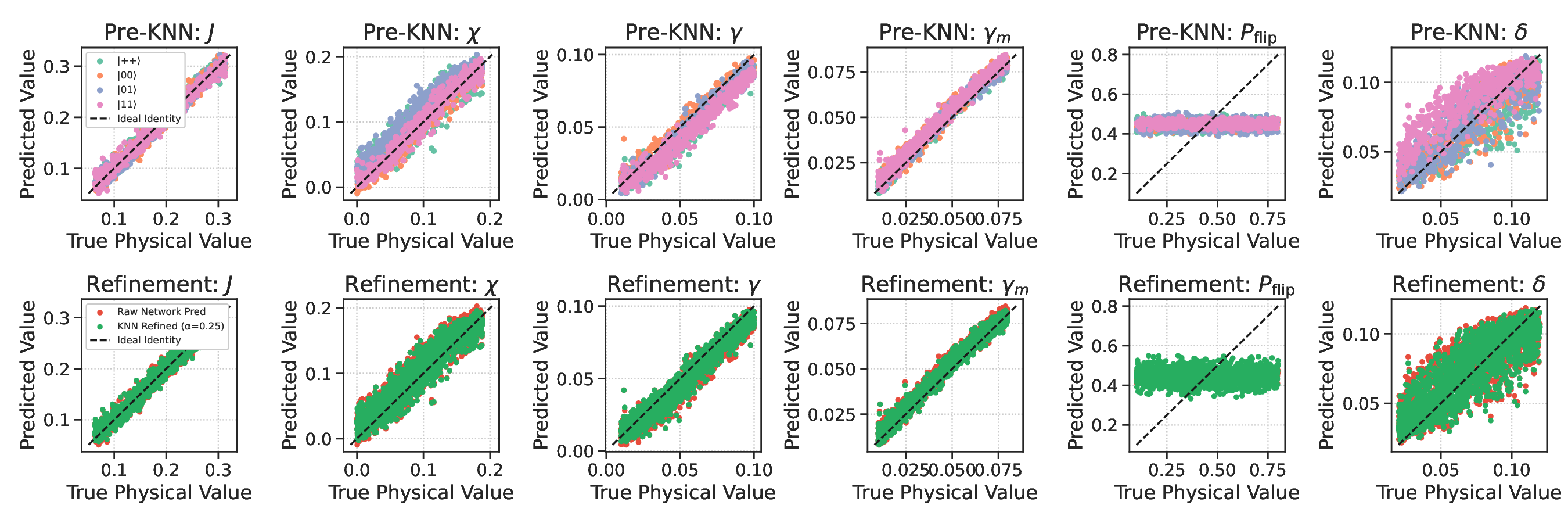}
\caption{Parity plots comparing predicted and ground-truth parameter values in the DMN environment before and after kNN refinement. Clustering along the identity line indicates good identifiability of the coherent and dissipative parameters, whereas the predictions for $\Gamma_{\mathrm{flip}}$ are uninformative. In the panels, $\Gamma_{\mathrm{flip}}$ is labelled $P_{\mathrm{flip}}$ and $\delta_{\mathrm{shift}}$ is labelled $\delta$.}
\label{fig:dmn_parity}
\end{figure}

The parity plots in Fig.~\ref{fig:dmn_parity} illustrate this difference. Predictions for $J$, $\gamma$, and $\gamma_m$ lie close to the identity line, reflecting clear imprints on the measured trajectories. For $\Gamma_{\mathrm{flip}}$, the predictions collapse to a narrow band irrespective of the true value, i.e.\ the network effectively returns the mean of the training distribution. Different switching statistics thus produce nearly indistinguishable ensemble-averaged trajectories, and recovering $\Gamma_{\mathrm{flip}}$ would require additional information, such as longer observation windows, stronger priors, or multi-time correlation measurements.

\subsubsection{Latent Manifold Refinement via kNN}

The kNN refinement improves parameters selectively (Table~\ref{tab:dmn_knn_improvement}). For quantities that are already well resolved, it reduces the RMSE by $8.8\%$ for $\chi$, $9.1\%$ for $\gamma_m$, and $4.6\%$ for $\delta_{\mathrm{shift}}$. However, the refinement cannot recover information that is absent from the trajectories: for $\Gamma_{\mathrm{flip}}$, latent neighbors are not informative about the true value, the RMSE is essentially unchanged ($+0.7\%$), and $R^2$ remains near zero.

\begin{table}[tbp]
\centering
\footnotesize
\caption{State-averaged change in prediction performance after kNN refinement in the DMN environment. Negative MAE/RMSE values denote error reduction; $R^2$ changes are given in percentage points (pp).}
\label{tab:dmn_knn_improvement}
\begin{tabular}{lrrr}
\toprule
\textbf{Parameter} & $\Delta$MAE (\%) & $\Delta$RMSE (\%) & $\Delta R^2$ (pp) \\
\midrule
$J$ & -0.6 & -1.1 & +0.08 \\
$\chi$ & -9.3 & -8.8 & +1.28 \\
$\gamma$ & -5.8 & -5.2 & +0.40 \\
$\gamma_m$ & -10.6 & -9.1 & +0.47 \\
$\Gamma_{\mathrm{flip}}$ & +0.2 & +0.7 & -1.41 \\
$\delta_{\mathrm{shift}}$ & -4.2 & -4.6 & +2.54 \\
\bottomrule
\end{tabular}
\end{table}

\subsubsection{Trajectory-Level Dynamical Consistency}

\begin{figure}[tbp]
\centering
\includegraphics[width=0.95\linewidth]{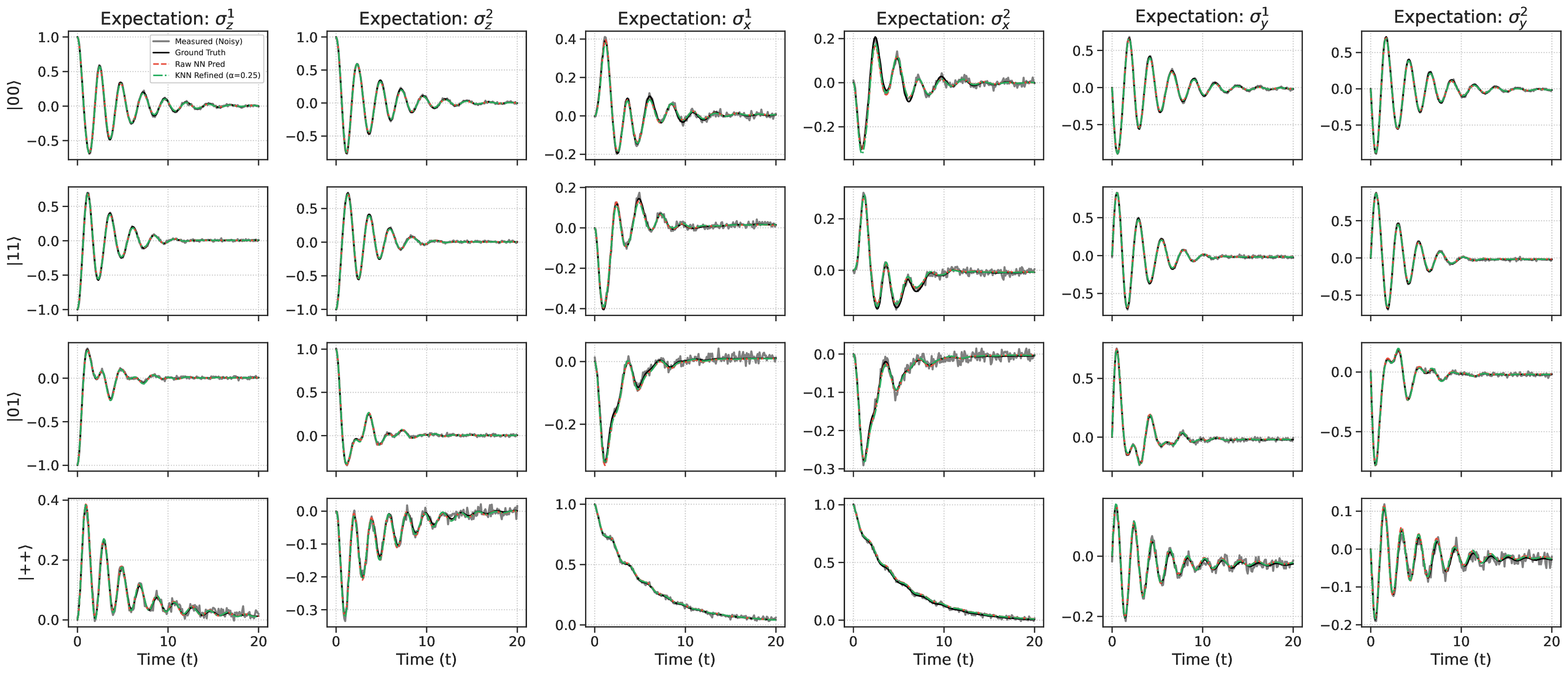}
\caption{Reconstruction of expectation-value trajectories in the DMN environment before and after kNN refinement. The reconstructed traces capture the dominant coherent and dissipative features, with negligible difference between the two.}
\label{fig:dmn_reconstruction}
\end{figure}

Parameter errors do not necessarily translate into trajectory errors. Decoding the estimated parameters yields expectation-value trajectories (Fig.~\ref{fig:dmn_reconstruction}) that track the dominant oscillations, relaxation, and long-time behavior. The trajectories before and after kNN refinement are nearly superimposed, indicating that the refinement acts as a small correction rather than changing the predicted dynamics. That the trajectories are reproduced well despite the large error in $\Gamma_{\mathrm{flip}}$ is consistent with the observables being nearly insensitive to the switching statistics in this regime.

\subsection{Scaling to $N$-Qubit Systems}
\label{sec:scaling_n_qubits}

We evaluate system-size scaling by extending parameter reconstruction from 2 qubits to $N \in \{3,5,7\}$. Although the Hilbert-space dimension grows exponentially as $2^N$, the target parameter vector remains fixed at the four physical rates $(J,\chi,\gamma,\gamma_m)$. This provides a test of whether the inverse mapping remains identifiable as the dynamical complexity and number of symmetry sectors increase with system size.

\subsubsection{Effect of System Size}

The raw neural-network results are summarized in Table~\ref{tab:multiple_qubits_pre_knn}. Parameter estimation remains highly accurate for $N=3$ and $N=5$, with most parameters achieving $R^2>0.91$ across the different initial states. At $N=7$, the degradation becomes more pronounced and depends on both the parameter and the initial state.

\begin{table*}[htb]
\centering
\footnotesize
\caption{Neural-network parameter reconstruction before kNN refinement for
$N=3,5,7$ qubits across the considered initial preparations.}
\label{tab:multiple_qubits_pre_knn}
\begin{tabular}{llccc|ccc|ccc}
\toprule
& &
\multicolumn{3}{c|}{\textbf{$N=3$}} &
\multicolumn{3}{c|}{\textbf{$N=5$}} &
\multicolumn{3}{c}{\textbf{$N=7$}} \\
\textbf{State} &
\textbf{Param.} &
\textbf{MAE} & \textbf{RMSE} & \boldmath{$R^2$} &
\textbf{MAE} & \textbf{RMSE} & \boldmath{$R^2$} &
\textbf{MAE} & \textbf{RMSE} & \boldmath{$R^2$} \\
\midrule

\multirow{4}{*}{$|+\rangle^{\otimes N}$}
& $J$
& 0.0071 & 0.0092 & 0.9839
& 0.0079 & 0.0099 & 0.9821
& 0.0214 & 0.0265 & 0.8745 \\
& $\chi$
& 0.0142 & 0.0184 & 0.8865
& 0.0109 & 0.0133 & 0.9377
& 0.0245 & 0.0304 & 0.7100 \\
& $\gamma$
& 0.0055 & 0.0064 & 0.9384
& 0.0028 & 0.0034 & 0.9825
& 0.0046 & 0.0057 & 0.9549 \\
& $\gamma_m$
& 0.0014 & 0.0019 & 0.9915
& 0.0017 & 0.0021 & 0.9896
& 0.0028 & 0.0036 & 0.9702 \\
\midrule

\multirow{4}{*}{$|0\rangle^{\otimes N}$}
& $J$
& 0.0187 & 0.0211 & 0.9172
& 0.0134 & 0.0159 & 0.9503
& 0.0179 & 0.0221 & 0.9040 \\
& $\chi$
& 0.0068 & 0.0087 & 0.9748
& 0.0067 & 0.0084 & 0.9766
& 0.0169 & 0.0206 & 0.8591 \\
& $\gamma$
& 0.0027 & 0.0035 & 0.9804
& 0.0025 & 0.0032 & 0.9849
& 0.0062 & 0.0082 & 0.8890 \\
& $\gamma_m$
& 0.0032 & 0.0038 & 0.9642
& 0.0017 & 0.0022 & 0.9890
& 0.0043 & 0.0052 & 0.9275 \\
\midrule

\multirow{4}{*}{$|1 \,0.\,1\cdots1\rangle$}
& $J$
& 0.0071 & 0.0089 & 0.9850
& 0.0092 & 0.0106 & 0.9773
& 0.0117 & 0.0149 & 0.9540 \\
& $\chi$
& 0.0111 & 0.0131 & 0.9414
& 0.0056 & 0.0071 & 0.9834
& 0.0114 & 0.0143 & 0.9252 \\
& $\gamma$
& 0.0033 & 0.0041 & 0.9753
& 0.0023 & 0.0030 & 0.9871
& 0.0061 & 0.0073 & 0.9307 \\
& $\gamma_m$
& 0.0022 & 0.0030 & 0.9787
& 0.0022 & 0.0028 & 0.9802
& 0.0053 & 0.0068 & 0.8948 \\
\midrule

\multirow{4}{*}{$|1\rangle^{\otimes N}$}
& $J$
& 0.0167 & 0.0189 & 0.9322
& 0.0120 & 0.0143 & 0.9619
& 0.0129 & 0.0167 & 0.9425 \\
& $\chi$
& 0.0071 & 0.0094 & 0.9688
& 0.0097 & 0.0116 & 0.9516
& 0.0188 & 0.0226 & 0.8145 \\
& $\gamma$
& 0.0028 & 0.0036 & 0.9799
& 0.0024 & 0.0030 & 0.9872
& 0.0052 & 0.0064 & 0.9358 \\
& $\gamma_m$
& 0.0025 & 0.0030 & 0.9773
& 0.0016 & 0.0020 & 0.9900
& 0.0052 & 0.0066 & 0.8837 \\
\bottomrule
\end{tabular}
\end{table*}

The dissipative parameters $\gamma$ and $\gamma_m$ remain comparatively robust at the largest system size. In particular, $\gamma$ maintains $R^2\geq0.889$ across all tested states, while $\gamma_m$ remains above $R^2=0.883$ for all preparations. These parameters are associated with local dissipative processes whose signatures remain observable as the system size increases.

The coherent parameters show a stronger dependence on the initial state. This is particularly evident for $\chi$ at $N=7$. For the uniform superposition $|+\rangle^{\otimes N}$, the reconstruction reaches only $R^2=0.7100$, whereas the structured state
$|1\,0\,1\cdots1\rangle$ gives $R^2=0.9252$. The difference indicates that the initial state strongly affects how clearly the coherent interaction is encoded in the measured dynamics. The structured preparation introduces spatial inhomogeneity that can distinguish local interference patterns, while the uniform state has greater symmetry and can therefore make some interaction signatures less distinguishable in the measured observables.

\subsubsection{Manifold Refinement and Trajectory Fidelity}

We next examine whether the kNN post-processing remains beneficial as the system size increases. As in the two-qubit case, $\alpha$ is selected for each system size by a sweep over $[0,1]$.

The state-averaged improvements are reported in Table~\ref{tab:knn_improvement}. The refinement procedure reduces the RMSE for most parameters and system sizes, with the largest improvement occurring for $J$ at $N=5$, where the RMSE decreases by $12.3\%$. At $N=7$, the refinement continues to improve the reconstruction of $\chi$, $\gamma$, and $\gamma_m$, with corresponding RMSE reductions of $5.7\%$, $5.8\%$, and $9.1\%$. Not every parameter benefits equally. For example, the reconstruction of $\gamma$ at $N=5$ exhibits a small RMSE increase of $3.2\%$. This indicates that local refinement can occasionally introduce a small bias when the nearest neighbors are not sufficiently representative of the local parameter dependence. Nevertheless, the overall trend remains favorable: at $N=3$ and $N=7$, the kNN correction improves the $R^2$ value for every parameter.

\begin{table}[tbp]
\centering
\footnotesize
\caption{State-averaged relative changes after kNN refinement grouped by
system size $N$. Negative $\Delta$MAE and $\Delta$RMSE values indicate
improvements, while $\Delta R^2$ is reported in percentage points (pp).}
\label{tab:knn_improvement}
\begin{tabular}{c c c c c}
\toprule
\textbf{$N$} &
\textbf{Parameter} &
\boldmath{$\Delta$MAE (\%)} &
\boldmath{$\Delta$RMSE (\%)} &
\boldmath{$\Delta R^2$ (pp)} \\
\midrule

\multirow{4}{*}{3}
& $J$        & $-12.2$ & $-9.3$ & $+1.53$ \\
& $\chi$     & $-6.2$  & $-6.7$ & $+0.90$ \\
& $\gamma$   & $-8.1$  & $-5.7$ & $+0.63$ \\
& $\gamma_m$ & $-9.4$  & $-9.3$ & $+0.52$ \\
\midrule

\multirow{4}{*}{5}
& $J$        & $-15.7$ & $-12.3$ & $+0.82$ \\
& $\chi$     & $-2.7$  & $-1.4$  & $+0.20$ \\
& $\gamma$   & $+3.3$  & $+3.2$  & $-0.08$ \\
& $\gamma_m$ & $-0.7$  & $-1.4$  & $+0.08$ \\
\midrule

\multirow{4}{*}{7}
& $J$        & $-2.6$  & $-2.8$ & $+0.71$ \\
& $\chi$     & $-7.0$  & $-5.7$ & $+1.71$ \\
& $\gamma$   & $-7.5$  & $-5.8$ & $+0.79$ \\
& $\gamma_m$ & $-10.0$ & $-9.1$ & $+1.58$ \\

\bottomrule
\end{tabular}
\end{table}

The parameter-level improvements are also reflected in the reconstructed dynamics. Decoding the refined parameters reduces the trajectory error at every tested system size (Table~\ref{tab:scaling_comparison}). For $N=7$, for example, the trajectory MSE decreases from $2.58\times10^{-4}$ before refinement to $2.32\times10^{-4}$ after refinement. This confirms that the parameter-level improvements translate into improved reconstruction of the underlying dynamics rather than simply improving the numerical parameter metrics.

\subsubsection{Computational Scaling and Runtime Advantage}

A major advantage of the inverse framework is that inference avoids repeatedly solving the full many-body dynamics. The computational scaling is summarized in Table~\ref{tab:scaling_comparison}.

Let $d=2^N$ denote the Hilbert-space dimension and let $N_t$ denote the number of time steps. A direct solution of the master equation operates on the density matrix, whose vectorized representation has dimension $d^2=4^N$. Consequently, the computational cost of the forward problem increases rapidly with system size. The measured QuTiP runtimes for a single trajectory increase from $133\,\mathrm{ms}$ at $N=2$ to $47{,}890\,\mathrm{ms}$ at $N=7$. A conventional estimator that fits the parameters by repeatedly simulating the dynamics requires many such forward solutions per estimate, so this cost is incurred many times for every measurement record.

In contrast, neural-network inference operates on the measured time-series representation using a fixed network architecture. The total number of network parameters increases only from $13{,}258$ to $23{,}008$ over the tested range, while the measured inference time remains between approximately $1.50$ and $2.25\,\mathrm{ms}$. The kNN refinement introduces only a small additional cost because the nearest-neighbor search is performed in the low-dimensional learned feature space.

\begin{table}[tbp]
\centering
\footnotesize
\caption{Total number of network parameters, per-trajectory network inference time and QuTiP forward-simulation time, and reconstructed trajectory MSE before and after kNN refinement, for $N$ qubits.}
\label{tab:scaling_comparison}
\begin{tabular}{c c c c c c}
\toprule
\textbf{$N$} &
\textbf{Params.} &
\makecell{\textbf{NN Time}\\\textbf{[ms]}} &
\makecell{\textbf{QuTiP Time}\\\textbf{[ms]}} &
\makecell{\textbf{MSE}\\\textbf{(Pre-kNN)}} &
\makecell{\textbf{MSE}\\\textbf{(Post-kNN)}} \\
\midrule
2 & 13{,}258 & $1.50$ & $133$     & $1.25\times10^{-4}$ & $8.00\times10^{-5}$ \\
3 & 14{,}776 & $1.65$ & $213$     & $1.09\times10^{-4}$ & $8.10\times10^{-5}$ \\
5 & 18{,}460 & $1.90$ & $2{,}200$   & $7.30\times10^{-5}$ & $6.10\times10^{-5}$ \\
7 & 23{,}008 & $2.25$ & $47{,}890$  & $2.58\times10^{-4}$ & $2.32\times10^{-4}$ \\
\bottomrule
\end{tabular}
\end{table}

The resulting scaling behavior highlights the distinction between forward simulation and inverse inference. While the cost of generating the dynamics increases rapidly with $N$, the trained network can infer the four physical parameters in approximately milliseconds. The latent space refinement preserves this advantage while providing an additional local correction. Thus, once the network has been trained, the proposed framework offers a substantially faster route to repeated parameter estimation than solving the full forward master equation for every measurement. This advantage is amortized: generating the $10{,}000$ training trajectories requires the same kind of forward simulations, whose cost grows exponentially with $N$. The offline cost is therefore worthwhile when many estimates are needed on the same device model, for instance for repeated recalibration or drift tracking.

\section{Conclusion}
\label{sec:sec7}

In this work, we presented a lightweight framework for amortized parameter estimation of open quantum systems directly from sparse, time-resolved expectation-value trajectories. A compact conditional encoder--decoder infers the Hamiltonian and dissipation parameters in a single forward pass, while a decoder branch regenerates the measured trajectory from the inferred parameters. The computational cost is thereby shifted to an offline training phase, enabling millisecond-scale inference suitable for repeated characterization.

Our results show that identifiability is determined primarily by the experiment design rather than by the estimator. Without driving, the information content depends strongly on the initial state: symmetry renders computational-basis states such as $|00\rangle$ and $|11\rangle$ largely or entirely uninformative about the coherent parameters, and richer measurement sets cannot compensate for this. A coherent drive removes these degeneracies, and most of the benefit is already obtained when the drive covers only $12.5\%$ of the observation window, where the state-averaged $R^2$ of all four core parameters exceeds $0.96$ with the standard single-qubit Pauli measurements. Correlation measurements beyond this set add comparatively little. A kNN refinement in the learned latent space reduces the mean RMSE by up to $16\%$ without retraining. In the DMN environment, the core parameters and the shift amplitude remain recoverable, whereas the telegraph switching statistics are not identifiable from ensemble-averaged trajectories. The approach scales to chains of seven qubits with $13$k--$23$k network parameters, retaining $R^2>0.87$ for the exchange coupling and both dissipation rates, while the reconstruction of $\chi$ degrades for symmetric initial states.

Several limitations remain. All results are obtained on simulated data, with a parameter regime that is more strongly dissipative than current superconducting devices and a fixed, known model structure. The network must be retrained when the system size, observable set, or drive protocol changes, and the offline cost of generating training data grows exponentially with the number of qubits.

Future work will pursue two natural extensions: overcoming the Hilbert-space scaling of data generation with tensor-network representations such as matrix product states, and validating the framework through hardware-in-the-loop deployments on superconducting and trapped-ion platforms.

\appendix

\section{Extended Parameter Identifiability Analysis Across Initial States}
\label{app:parameter_identifiability}

This appendix details how the trajectory error landscapes of Section~\ref{sec:sec4} are computed, gives a local interpretation of their shape, and discusses the state-resolved landscapes for the undriven and continuously driven two-qubit system.

\subsection{Computation of the Error Landscapes}

The landscapes are evaluated for the two-qubit system with the standard measurement protocol in the static-shift environment, using noise-free trajectories on the time grid of Section~\ref{sec:sec5} ($T=200$ points over $20\,\mathrm{ns}$). The reference parameters are $J^*/2\pi=0.03\,\mathrm{GHz}$, $\chi^*/2\pi=0.015\,\mathrm{GHz}$, $\gamma^*=0.05\,\mathrm{ns^{-1}}$, $\gamma_m^*=0.04\,\mathrm{ns^{-1}}$, and $\delta_{\mathrm{shift}}^*=0.07\,\mathrm{rad\,ns^{-1}}$; $\Gamma_{\mathrm{flip}}$ does not enter the static-shift dynamics. For each of the six pairs $(p_i,p_j)$ of the core parameters $(J,\chi,\gamma,\gamma_m)$, both parameters are varied on an $18\times18$ grid spanning their full sampling ranges, while all other parameters are kept at their reference values, and the discrepancy $\mathcal{E}_{ij}(p_i,p_j)$ of Eq.~\eqref{eq:identifiability_loss} is evaluated at every grid point. This is done for each of the four initial states, once without driving ($\Omega=0$) and once with continuous driving ($\Omega_0/2\pi=0.2\,\mathrm{GHz}$). In the figures, $J$ and $\chi$ are shown as $J/2\pi$ and $\chi/2\pi$ in GHz.

\subsection{Local Interpretation}

Within a selected parameter pair, identifiability requires the zero-error set to contain only the reference point,
\begin{equation}
\mathcal{E}_{ij}(p_i,p_j)=0
\quad\Longleftrightarrow\quad
(p_i,p_j)=(p_i^*,p_j^*),
\label{eq:structural_identifiability}
\end{equation}
so that additional zero-error configurations, such as flat valleys through $p^*$, indicate degeneracies. Near $p^*$, the landscape is governed by the Hessian
\begin{equation}
H^{(ij)}_{kl}
=
\left.
\frac{\partial^2\mathcal{E}_{ij}}
{\partial p_k\partial p_l}
\right|_{p=p^*}
=
\frac{2}{N_{\mathrm{obs}}T}
\sum_{n=1}^{N_{\mathrm{obs}}}
\sum_{m=1}^{T}
\mathcal{J}_{nk}(t_m)\,\mathcal{J}_{nl}(t_m),
\label{eq:hessian_jacobian}
\end{equation}
where
\begin{equation*}
\mathcal{J}_{nk}(t)=\left.\frac{\partial y_n(p,t)}{\partial p_k}\right|_{p=p^*}
\end{equation*}
are the trajectory sensitivities and $k,l\in\{i,j\}$. The second equality holds exactly because the residual vanishes at $p^*$, so $H^{(ij)}$ is the Gram matrix of the trajectory sensitivities $\mathcal{J}$ and is positive semidefinite. Locally, $\mathcal{E}_{ij}\simeq\frac{1}{2}\,\delta p^{\mathsf T}H^{(ij)}\delta p$ with $\delta p=(p_i-p_i^*,\,p_j-p_j^*)^{\mathsf T}$. A near-zero eigenvalue of $H^{(ij)}$ therefore corresponds to a parameter combination to which all observables are insensitive to first order, and appears as a flat valley in the landscape; a positive-definite $H^{(ij)}$ gives a localized minimum, whose anisotropy reflects the eigenvalue ratio. We do not evaluate $H^{(ij)}$ numerically, but use Eq.~\eqref{eq:hessian_jacobian} to interpret the landscapes in Figs.~\ref{fig:landscape_grids_undriven} and \ref{fig:landscape_grids_driven}.

\subsection{Influence of Driving and Initial State}

\begin{figure}[htb]
    \centering
    \begin{subfigure}{0.49\textwidth}
        \centering
        \includegraphics[width=\linewidth]{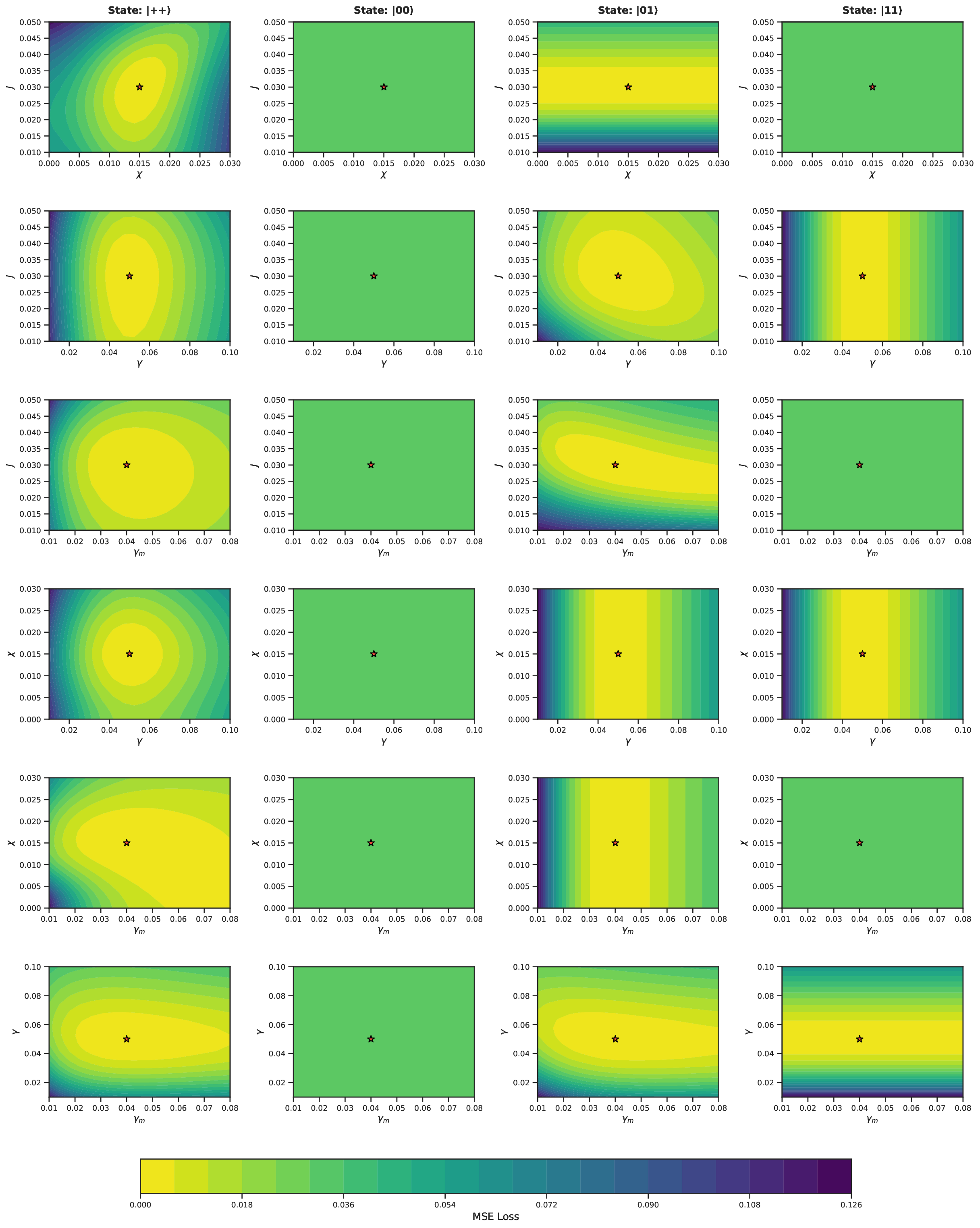}
        \caption{Undriven regime ($\Omega=0$).}
        \label{fig:landscape_grids_undriven}
    \end{subfigure}
    \hfill
    \begin{subfigure}{0.49\textwidth}
        \centering
        \includegraphics[width=\linewidth]{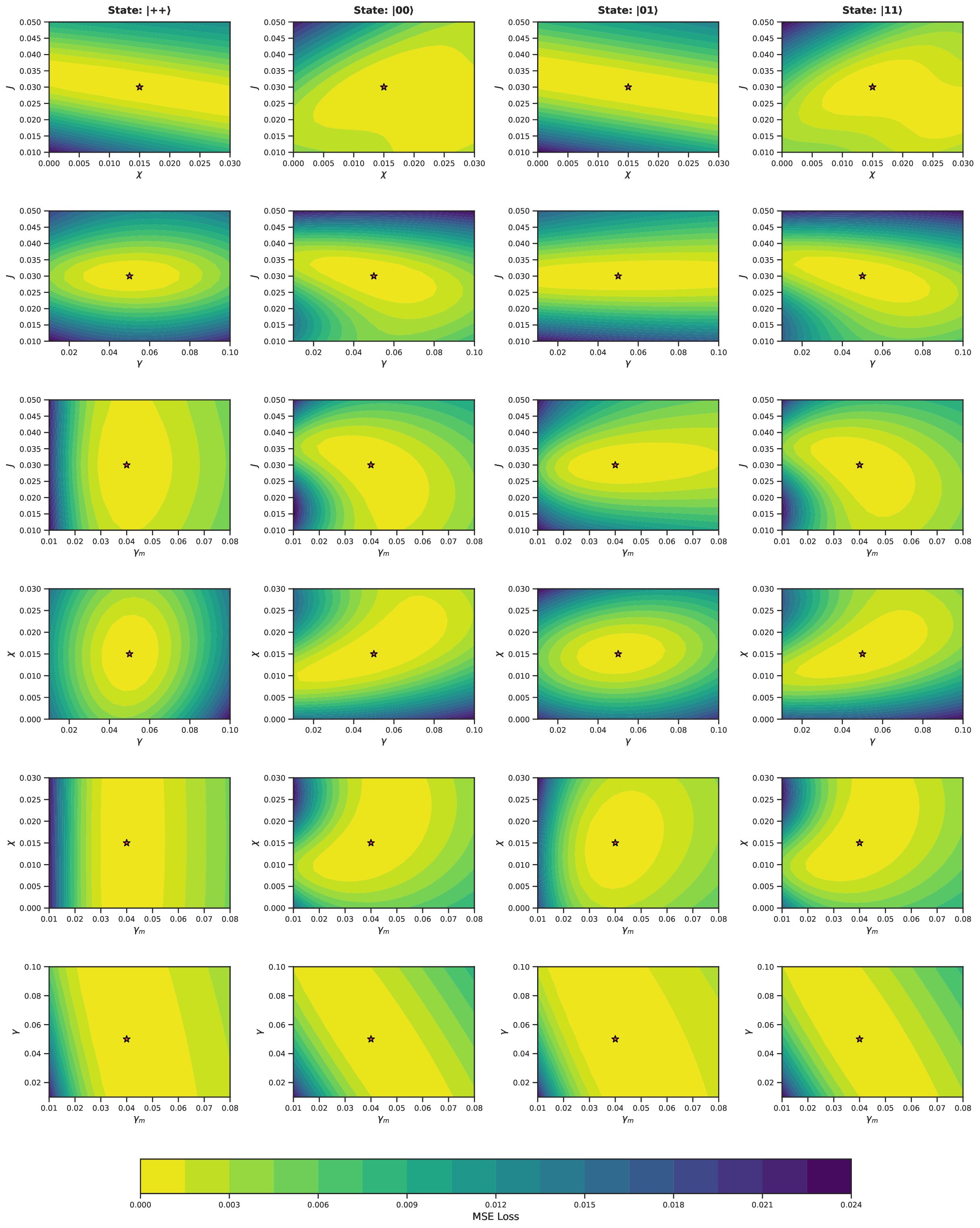}
        \caption{Coherently driven regime ($\Omega_0/2\pi=0.2\,\mathrm{GHz}$).}
        \label{fig:landscape_grids_driven}
    \end{subfigure}
    \caption{Trajectory error landscapes $\mathcal{E}_{ij}(p_i,p_j)$ of the undriven (left) and continuously driven (right) two-qubit systems. Each panel shows one parameter pair (rows) for one initial state (columns) on its own 20-level color scale, so colors indicate the shape of a landscape rather than absolute values across panels; the color bar refers to the bottom-right panel. The red star marks the reference point $p^*$, and the single-flip state is labelled $|01\rangle$ (see Section~\ref{sec:sec5}).}
    \label{fig:landscape_grids}
\end{figure}

\paragraph{Undriven regime ($\Omega=0$)}
Without driving, the shape of the landscapes depends strongly on the initial state (Fig.~\ref{fig:landscape_grids_undriven}), in line with the symmetry arguments of Section~\ref{sec:undriven} and the accuracies in Table~\ref{tab:undriven_r2_stratified}:
\begin{itemize}
    \item \textbf{$|00\rangle$:} the state is an eigenstate of $H_0$ and a fixed point of both dissipators, so it does not evolve. All trajectories coincide, $\mathcal{E}_{ij}$ vanishes identically, and no parameter pair is identifiable.
    \item \textbf{$|11\rangle$:} relaxation produces a strong population signal, so the landscapes are curved along $\gamma$. They are nearly flat along $J$, $\chi$, and $\gamma_m$, because relaxation populates the single-excitation subspace incoherently and the resulting mixture is nearly insensitive to the exchange interaction, to the $\sigma_z\sigma_z$ term, and to dephasing.
    \item \textbf{$|10\rangle$:} excitation exchange and relaxation produce curvature along $J$, $\gamma$, and $\gamma_m$. The landscapes remain flat along $\chi$, which only contributes a global phase within the single-excitation subspace.
    \item \textbf{$|++\rangle$:} the initial coherences make the trajectories sensitive to all four parameters, but the minima are anisotropic, indicating weakly constrained parameter combinations.
\end{itemize}
The choice of initial state alone therefore does not lift all degeneracies of the undriven dynamics.

\paragraph{Coherently driven regime ($\Omega\neq 0$)}
The drive breaks the excitation-number conservation of $H_0$ and couples the previously isolated subspaces. In the driven landscapes (Fig.~\ref{fig:landscape_grids_driven}), the flat valleys disappear for the investigated parameter pairs, and all four initial states, including $|00\rangle$, show localized minima at $p^*$. In terms of Eq.~\eqref{eq:hessian_jacobian}, the drive generates sensitivities to all four parameters, consistent with the strong reduction of the state dependence in Table~\ref{tab:driven_r2_stratified}. Coherent driving thus turns parameter estimation problems that are ill-posed without driving into well-conditioned ones for all four initial states considered.

\section{Extended $N$-qubit analysis}
\label{app:n_qubit_plots}

\begin{figure}[tbp]
    \centering
    \begin{subfigure}{\linewidth}
        \centering
        \includegraphics[width=0.7\linewidth]{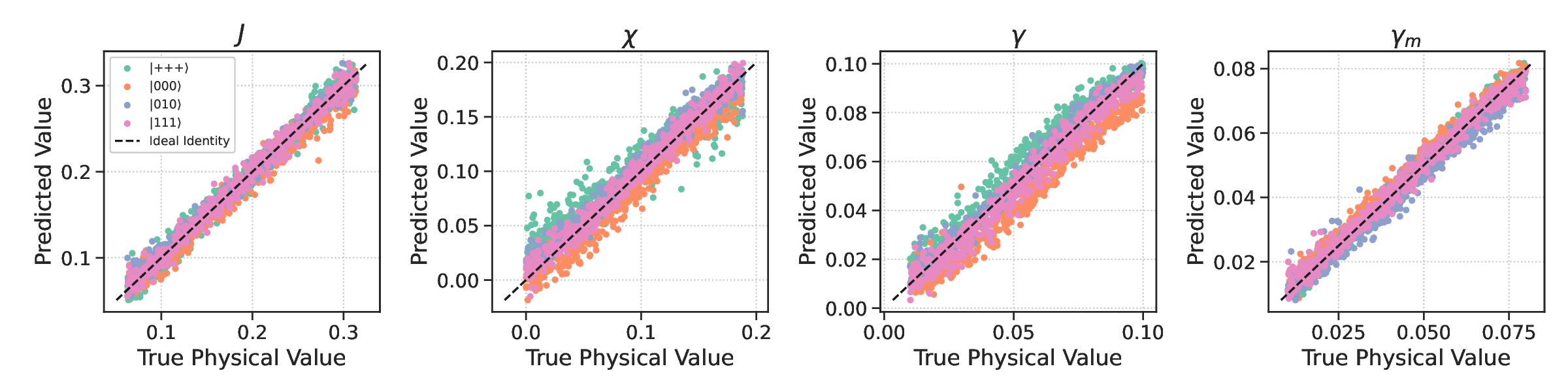}
        \caption{$N = 3$ qubits}
        \label{fig:scatter_n3}
    \end{subfigure}\\[1em]
    \begin{subfigure}{\linewidth}
        \centering
        \includegraphics[width=0.7\linewidth]{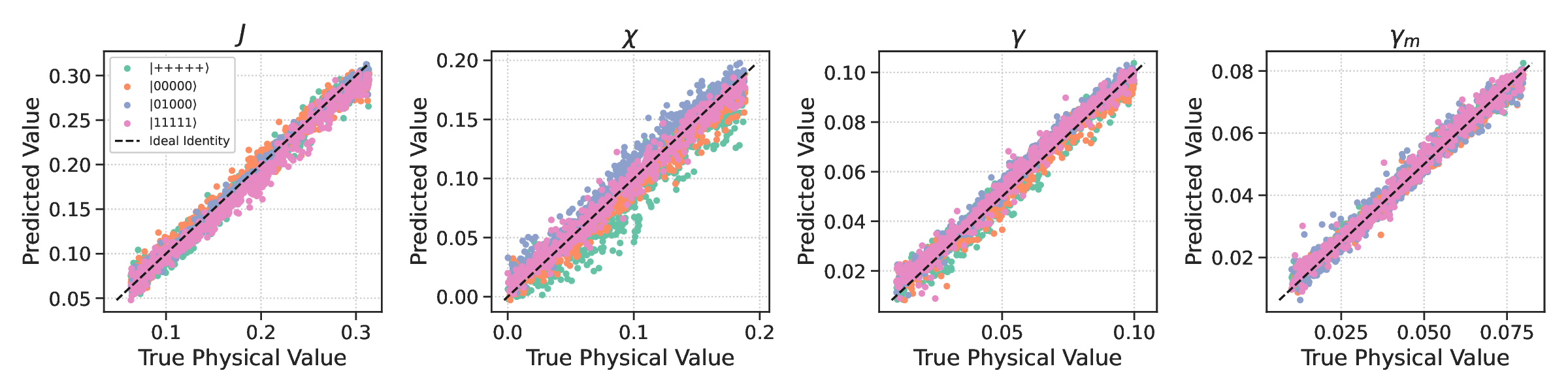}
        \caption{$N = 5$ qubits}
        \label{fig:scatter_n5}
    \end{subfigure}\\[1em]
    \begin{subfigure}{\linewidth}
        \centering
        \includegraphics[width=0.7\linewidth]{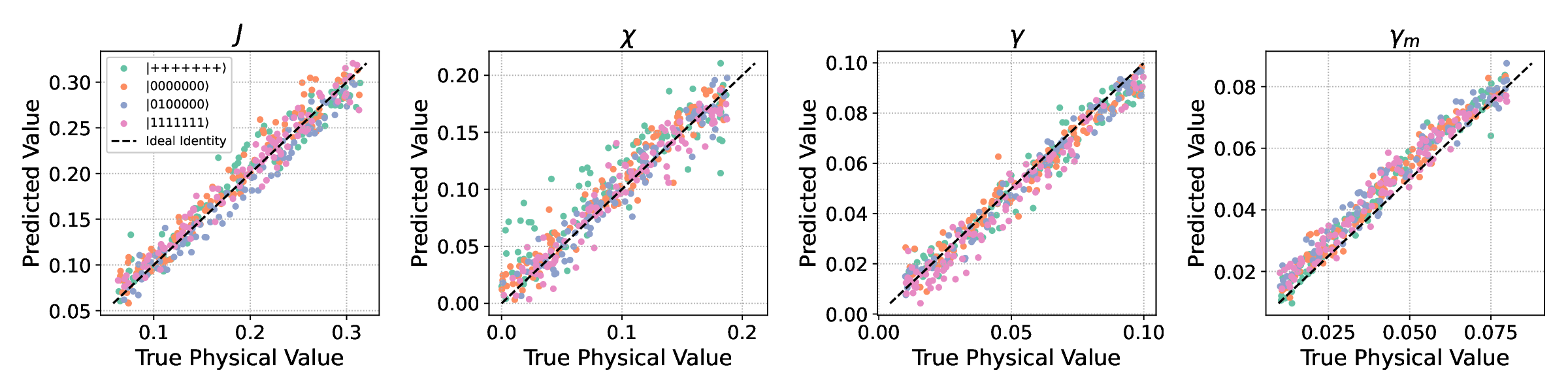}
        \caption{$N = 7$ qubits}
        \label{fig:scatter_n7}
    \end{subfigure}
    \caption{Predicted versus true values of $J$, $\chi$, $\gamma$, and $\gamma_m$ for $N \in \{3, 5, 7\}$ (continuous drive, standard protocol, held-out split, before kNN refinement), colored by initial state. The dashed line marks perfect agreement; $J$ and $\chi$ are in $\mathrm{rad\,ns^{-1}}$ and $\gamma$, $\gamma_m$ in $\mathrm{ns^{-1}}$.}
    \label{fig:scatter_all}
\end{figure}

\begin{figure*}[htb]
    \centering
    \begin{subfigure}{\linewidth}
        \centering
        \includegraphics[width=0.8\linewidth]{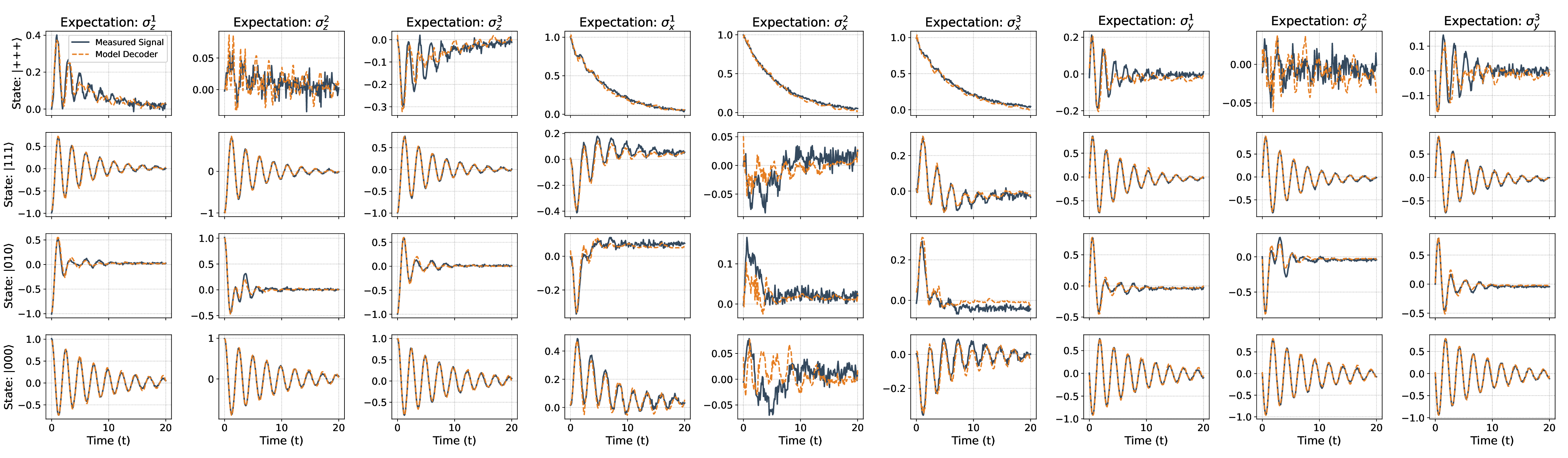}
        \caption{$N = 3$ qubits}
        \label{fig:reconstruct_n3}
    \end{subfigure}\\[1em]
    \begin{subfigure}{\linewidth}
        \centering
        \includegraphics[width=\linewidth]{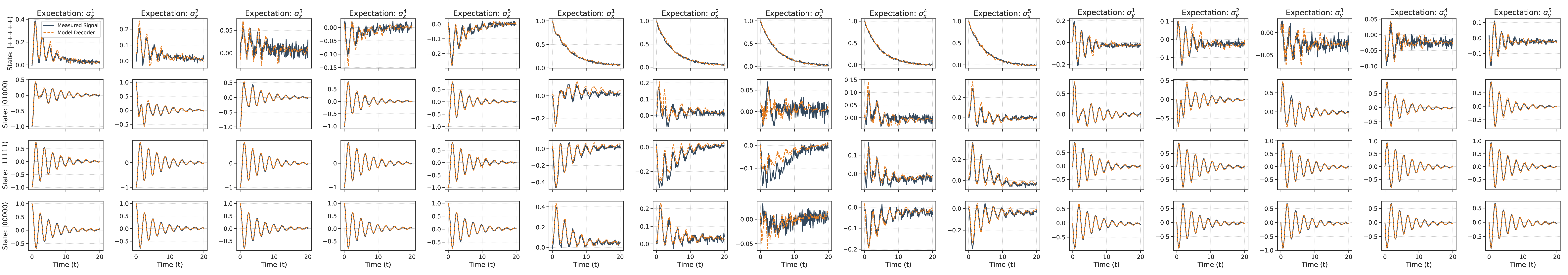}
        \caption{$N = 5$ qubits}
        \label{fig:reconstruct_n5}
    \end{subfigure}\\[1em]
    \begin{subfigure}{\linewidth}
        \centering
        \includegraphics[width=\linewidth]{figures/reconstruct_n7.eps}
        \caption{$N = 7$ qubits}
        \label{fig:reconstruct_n7}
    \end{subfigure}
    \caption{Measured (noisy) and decoder-reconstructed expectation values for one held-out trajectory per initial state (rows) and every measured channel (columns), for $N \in \{3, 5, 7\}$ under continuous driving. Time runs from $0$ to $20\,\mathrm{ns}$.}
    \label{fig:reconstruct_all}
\end{figure*}

Figures~\ref{fig:scatter_all} and \ref{fig:reconstruct_all} show the results that underlie Table~\ref{tab:multiple_qubits_pre_knn} for $N \in \{3, 5, 7\}$. For each system size, a separate dataset of $10{,}000$ continuously driven trajectories with the standard protocol is generated, and the network of Section~\ref{sec:sec4} is retrained with unchanged hyperparameters; only the number of input and output channels changes ($3N$ observables plus the four-dimensional initial-state label). The parity plots show the raw network predictions before kNN refinement, colored by initial state. The reconstruction plots compare, for one held-out trajectory per initial state, the noisy measured signals with the decoder output in every measured channel, ordered as $\sigma_z^{(i)}$, $\sigma_x^{(i)}$, $\sigma_y^{(i)}$ for $i=1,\ldots,N$.

For $N=3$ and $N=5$, the predictions for $J$, $\gamma$ and $\gamma_m$ cluster tightly along the identity line ($R^2 > 0.91$ for all initial states), and the decoder output closely follows the oscillation and damping envelopes of the measured signals. At $N=7$, where the Hilbert-space dimension is $d=128$ and the $21$ measured channels capture a much smaller fraction of the state information, $J$, $\gamma$ and $\gamma_m$ still retain $R^2 \ge 0.87$, while $\chi$ becomes strongly state dependent, ranging from $R^2 = 0.7100$ for $|+\rangle^{\otimes 7}$ to $R^2 = 0.9252$ for the single-flip state $|0100000\rangle$.

\clearpage
\bibliographystyle{iopart-num}
\bibliography{references}

\end{document}